\pdfoutput=1

\documentclass[apj,twocolumn]{openjournal}
\usepackage{amsmath}
\usepackage{booktabs}
\usepackage{multirow}
\usepackage{color}
\usepackage{soul}

\usepackage[dvipsnames]{xcolor} %

\usepackage[breaklinks,colorlinks,citecolor=blue,urlcolor=blue]{hyperref}
\usepackage{orcidlink}

\defcitealias{Shen2018}{S18}

\renewcommand{\arraystretch}{1.2}
\usepackage{listings}
\usepackage{color}
\definecolor{dkgreen}{rgb}{0,0.6,0}
\definecolor{gray}{rgb}{0.5,0.5,0.5}
\definecolor{mauve}{rgb}{0.58,0,0.82}
\definecolor{golden}{rgb}{0.86,0.65,0.01}
\begin{document}

\title{A magnetic white dwarf merger product orbiting the nearest known black hole}

\author{\vspace{0cm}Kareem El-Badry\,\orcidlink{0000-0002-6871-1752}$^{1,2}$}
\author{Hans-Walter Rix\,\orcidlink{0000-0003-4996-9069}$^{2}$}
\author{Kevin B. Burdge\,\orcidlink{0000-0002-7226-836X}$^{3,4}$}

\affiliation{$^1$Department of Astronomy, California Institute of Technology, 1200 E. California Blvd., Pasadena, CA 91125, USA}
\affiliation{$^2$Max-Planck Institute for Astronomy, Königstuhl 17, D-69117 Heidelberg, Germany}
\affiliation{$^3$Department of Physics, Massachusetts Institute of Technology, Cambridge, MA 02139, USA}
\affiliation{$^4$Kavli Institute for Astrophysics and Space Research, Massachusetts Institute of Technology, Cambridge, MA 02139, USA}
\email{Corresponding author: kelbadry@caltech.edu}

\begin{abstract}
We report discovery of Gaia BH27, a remarkable binary containing a white dwarf (WD) and a black hole (BH). The system has a 16.3-year orbital period: too long to be well-constrained based on {\it Gaia} DR4 data alone. We fit the orbit by combining astrometry from {\it Gaia} and ground-based observations spanning 26 years, yielding tight constraints on all parameters. The WD's light curve from the Zwicky Transient Facility displays coherent modulation tracing a 21.7-minute spin period. Using this signal as a clock, we track its changing light-travel time across the orbit over 10 years, obtaining an independent measurement of the orbit's size that agrees with the astrometry within a few percent. This makes it possible to tightly constrain all parameters of the orbit, including distance, fully independent of the {\it Gaia} data. We infer a BH mass of $8.9\pm 0.3\,M_\odot$ and a low eccentricity ($e=0.13$). The companion contributes less than 3\% of the system's light and can only be a BH or BH + compact object binary. The WD is itself unusual: it has a carbon-dominated atmosphere, a surface magnetic field of a few MG, and a mass of $1.1\,M_\odot$. These properties, together with its rapid rotation, are hallmarks of formation through a WD+WD merger, suggesting that the system was once a triple. At a distance of only 129 pc, Gaia BH27 is now the nearest known BH. The two currently nearest known BHs both have WD companions, suggesting that WDs are the most common luminous companions to BHs. We predict that joint analyses of {\it Gaia} DR5 data and archival astrometry, particularly from the Rubin Observatory's LSST survey, will yield many more WD+BH binaries.

\keywords{white dwarfs  -- astrometry -- stars: black holes}

\end{abstract}

\maketitle

\section{Introduction}
\label{sec:intro}
The Milky Way's population of dormant black holes (BHs) is beginning to come into view. Non-accreting BHs evaded detection for decades \citep[e.g.][]{Zeldovich1966, Trimble1969}, but over the last several years, spectroscopic and astrometric surveys have found a handful of them \citep[e.g.][]{Giesers2018, Giesers2019, Shenar2022, Mahy2022, El-Badry2023_bh1, El-Badry2023_bh2, GaiaCollaboration2024, Whitaker2026}. Very recently, the 4th data release of the {\it Gaia} mission \citep[DR4;][]{GaiaCollaboration2016, GaiaCollaboration2026} published epoch astrometry for more than 2 billion sources \citep{Hernandez2026}, as well as epoch radial velocities (RVs) for many of the brighter ones \citep{Sartoretti2026, Blomme2026}. These data have already yielded 23 new BHs in binaries \citep{Mazeh2026}, and more are likely waiting to be discovered. Dynamically confirmed BHs discovered with astrometry now outnumber those discovered via accretion, and the au-scale BH binary population provides new opportunities to understand the evolution of massive stars and stellar systems \citep[e.g.][]{Rastello2023, Generozov2024, DiCarlo2024, Kotko2024, Naoz2025, Kiato2026}.

{\it Gaia} data alone tightly constrain the orbits of all the BHs that {\it Gaia} has discovered so far. This generally limits their orbital periods to values of order the 5.5-year DR4 observing baseline, although fortuitous phase coverage can yield constrained orbits to somewhat longer periods \citep{GaiaCollaboration2024, Whitaker2026}. Combining data from {\it Gaia} and other surveys can constrain binaries with longer orbital periods. Although {\it Gaia} astrometry is in most cases far more precise than astrometry from other missions, older measurements significantly extend the observational baseline, which can make orbits with periods much longer than the {\it Gaia} baseline tractable. This approach is now routine for discovering long-period substellar and stellar companions to nearby stars: combining astrometry from {\it Hipparcos} and {\it Gaia} with radial velocities and/or direct imaging reveals hidden companions and constrains their dynamical masses \citep[e.g.][]{Brandt2019, Brandt2021}. It seems plausible that similar methods could uncover BHs in long-period binaries.

In this work, we present and characterize {\it Gaia} DR4 4557629495620225792, hereafter Gaia BH27, a binary containing a massive white dwarf (WD) in a longer-period orbit around a companion that is very likely a BH. Unlike the objects discussed by \citet{Mazeh2026}, the source has an orbital period too long for {\it Gaia} data alone to constrain well. However, astrometry from several ground-based surveys allows us to solve the orbit. Our analysis reveals an interesting but puzzling system: the orbit appears consistent with formation through stable mass transfer from the WD progenitor onto the BH, but the WD exhibits all the typical signs of being a merger product, suggesting the system was once a triple. Gaia BH27 is currently the nearest known BH to Earth, suggesting that such systems are likely relatively common.

The remainder of this paper is organized as follows. Section~\ref{sec:discovery} describes the source's discovery with {\it Gaia} data. Section~\ref{sec:orbit} describes our analysis of the {\it Gaia} and ground-based astrometry, which together span 26 years, and our joint fit of the orbit. It also presents a 21.7\,min rotational modulation signal in the WD's light curve, whose arrival time delays allow us to place a tight constraint on the system's orbit and distance that is independent of {\it Gaia}. Section~\ref{sec:wd} characterizes the WD via fitting of its spectrum and broadband  spectral energy distribution. Section~\ref{sec:companion} considers the nature of the companion, concluding that it must be a BH or BH + compact object binary. Section~\ref{sec:disc} compares Gaia BH27 to other known BH binaries and discusses challenges to modeling its formation. We conclude in Section~\ref{sec:conclusions}. Additional details about analysis of ground-based images and astrometry are provided in Appendix~\ref{sec:appendix}.

\section{Discovery}
\label{sec:discovery}

We discovered Gaia BH27 during a search for BH companions to sources with {\it Gaia} DR4 astrometry. The primary search involves fitting Keplerian orbits to the epoch astrometry of most {\it Gaia} sources, with the goal of making an astrometric orbit catalog somewhat more complete than the non-single star catalog released with DR4 \citep{Arenou2026}. In many cases, this resulted in a well-constrained orbit. \citet{El-Badry2026openorbit} present such orbits, including a sample likely to host BHs. In other cases, an orbital solution provides a good fit while a single-star solution does not, but the data do not constrain the parameters of the orbital solution well. This generally occurs when the orbital period is longer than the observing baseline. Some such objects received acceleration solutions in DR4, although Gaia BH27 did not.

As various works have previously explored \citep[e.g.][]{Andrews2023, Kinnion2026}, it is sometimes possible to prove that a companion must be massive even when the orbital parameters are uncertain. To identify such cases, we used the rejection sampling mode of \texttt{gaiamock} \citep{El-Badry2024} to sample astrometric parameters consistent with the {\it Gaia} data.  For each sample, we calculated the astrometric mass function (Equation~\ref{eq:fm}), which represents a lower limit on the mass of a star's unseen companion. We further inspected sources for which its $3\sigma$ lower limit is larger than $1\,M_\odot$. Gaia BH27 caught our attention because its long period and close distance result in a large predicted astrometric orbit, with a semimajor axis of order 100 mas. This makes it possible to test the orbit using archival astrometry from a variety of ground-based facilities. This paper focuses only on this system; we describe the full results of the search in El-Badry et al. (submitted).

Table~\ref{tab:system} summarizes the basic properties of Gaia BH27. The visible star is a moderately faint, $G = 17.95$, blue source in the Hercules constellation ($\alpha=$17:37:08.5; $\delta=$24:20:23). On the color-magnitude diagram, it falls on the faint edge of the WD cooling track, implying a high mass. The source has a six-parameter (single-star) solution in the DR4 \texttt{gaia\_source} table \citep{Hernandez2026}, but it has a high \texttt{ruwe = 6.2}, implying a very poor single-star fit \citep[e.g.][]{El-Badry2025}.

\section{The orbit}
\label{sec:orbit}

\subsection{{\it Gaia} epoch astrometry}
\label{sec:gaia_data}
We retrieved the source's CCD-level epoch astrometry \citep{Hernandez2026} from the {\it Gaia} archive \citep{deBruijne2026} and filtered it using standard flags: we excluded transits flagged as \texttt{blended} or \texttt{multipeak} and retained only along-scan measurements used by AGIS that had neither bit in the \texttt{ccd\_proc\_flags} mask \texttt{0x0050} set, removing CCD measurements with reduced-window processing or cosmetic issues. Within each transit, we rejected CCD measurements more than five times their formal uncertainty from the median. If at least three CCD measurements remained in a transit, we adopted their inverse-variance-weighted mean as the epoch-level measurement; otherwise, we discarded the transit. This filtering yields 114 epoch astrometry measurements spanning a period of 5.23 yr. As \citet{El-Badry2026openorbit} show, the formal uncertainties somewhat underestimate the true errors of very blue and very red sources. Using the empirical error inflation derived in that work, we inflate the epoch-level uncertainties by a factor of 1.14, resulting in a median astrometric uncertainty of 0.37 mas.

Fitting the {\it Gaia} astrometry alone yields a wide range of plausible orbits, with periods ranging from $\approx 4000$ to $\approx 10000$ days. However, essentially all of them yield a minimum companion mass of $\gtrsim 2\,M_\odot$ (Section~\ref{sec:diff_datasets}), prompting us to pursue ground-based astrometry.

\subsection{Ground-based imaging}
\label{sec:ground_imaging}

Numerous ground-based surveys and observing programs have observed Gaia BH27 over the last 30 years. We retrieve imaging data from the Sloan Digital Sky Survey (SDSS; \citealt{York2000}), the Zwicky Transient Facility (ZTF; \citealt{Bellm2019, Graham2019}), the Panoramic Survey Telescope and Rapid Response System (Pan-STARRS1; \citealt{Chambers2016}), the DECam DECaLS \citep{Dey2019} and DELVE \citep{Drlica-Wagner2021} surveys, and CFHT MegaCam \citep{Boulade2003}. Appendix~\ref{sec:appendix} describes the data from each survey, and Table~\ref{tab:ground} summarizes them. The number of images ranges from 3 for MegaCam to 3479 for ZTF. The orbit fit uses 3,538 ground-based astrometric measurements: the three CFHT exposures are averaged into a single position, while measurements from the other 3,537 exposures are fit individually.

We measure all positions relative to nearby stars and tie them to the {\it Gaia} DR4 reference frame exposure by exposure. Gaia BH27 lies 49\arcsec\ east of a bright $G=8.3$ star ({\it Gaia} DR4 4557629392541015808), whose halo, diffraction spikes, and bleed trails contaminate the astrometry from ground-based surveys to varying degrees; Appendix~\ref{sec:appendix} describes how we correct for resulting shifts in the astrometry when necessary. The WD is significantly bluer ($G_{\rm BP}-G_{\rm RP}=-0.27$) than the nearby stars (median $G_{\rm BP}-G_{\rm RP}=1.15$). This causes atmospheric refraction to displace it toward the zenith relative to the reference stars, particularly in blue bands. Fortunately, we can model and correct this effect (Section~\ref{sec:dcr}).

ZTF provides catalogs of single-exposure positions from point-spread function (PSF) fitting; for ZTF, we use the catalog positions and only refine the frame solution. For SDSS, MegaCam, Pan-STARRS1, and DECam data, we instead measure centroids on the images ourselves (Appendix~\ref{sec:app_centroids}), either because the halo of the bright star biases the catalog positions (SDSS and Pan-STARRS1), or because no single-exposure catalog exists.

An unrelated star of similar brightness ($G=17.8$, {\it Gaia} DR4 4557629491322109184) lies 5\farcs4 to the northwest. It is well separated from the WD in all the data we analyze and thus serves as a useful check on the fidelity of the astrometry.

\subsubsection{Astrometric reference frame}
\label{sec:app_frame}

We select astrometric reference stars from {\it Gaia} DR4 \citep{GaiaCollaboration2026, Hernandez2026} within $\approx$5\arcmin\ of the WD. We require these sources to have a six-parameter single-star astrometric solution with ${\tt ruwe}<1.4$, apparent magnitude $13.5<G<19.5$, and no close neighbors within 4\arcsec\ that are less than 3 mag fainter than the reference stars. This leaves 163 reference stars. We hold out 29 stars as control stars: the neighbor at 5\farcs4, and 28 stars that pass the same cuts, lie within 200\arcsec\ of the WD, and have $G$ magnitudes within $\pm 0.7$ mag of it. We do not use the control stars to define the frame, and we measure them in the same way as the WD, so their residuals from the {\it Gaia} positions can measure realistic astrometric uncertainties and biases for a source of the WD's brightness.

For each exposure, we propagate the reference stars from the DR4 reference epoch to the epoch of observation using their DR4 proper motions and parallaxes. We compute the parallactic displacement at each epoch from the barycentric position of the Earth, which we take from \texttt{astropy} \citep{AstropyCollaboration2022}. We convert the right ascension and declination of each source to tangent-plane coordinates $(X_{\rm G},Y_{\rm G})$ with a gnomonic projection centered on the DR4 position of the WD. These are angular offsets from that position toward the east and north, respectively, and to first order $X_{\rm G}=\Delta\alpha\cos\delta$ and $Y_{\rm G}=\Delta\delta$. We do the same for the positions measured in the image, either from our own astrometric measurements or from survey catalogs (see Appendix~\ref{sec:appendix}), to obtain $(X,Y)$. We fit a six-parameter linear transformation,
\begin{equation}
    \label{eq:transformation}
    \begin{aligned}
    X_{\rm G} &= a_1 X + a_2 Y + a_3, \\
    Y_{\rm G} &= b_1 X + b_2 Y + b_3,
    \end{aligned}
\end{equation}
between the measured coordinates $(X,Y)$ of the reference stars and their {\it Gaia} coordinates $(X_{\rm G},Y_{\rm G})$. We iterate the fit four times, each time rejecting stars that deviate by more than three times the robust scatter of the residuals. We use only reference stars that fall on the same detector as the WD and have unproblematic photometry. For some images, we add additional terms to Equation~\ref{eq:transformation}. For the MegaCam images, whose headers include no distortion terms, we add quadratic terms in $(X,Y)$. For ZTF, we add a quadratic term in the sources' magnitudes and correct for a color-dependent offset (Appendix~\ref{sec:app_ztf}).

The reference stars used in each exposure lie within 2.5 to 5\arcmin\ of the WD, depending on the survey (Appendix~\ref{sec:appendix}). Distortions on smaller scales, which Equation~\ref{eq:transformation} cannot describe, leave residuals that are correlated between nearby reference stars, so a single transformation for the whole field can be in error by a few mas at the position of any one star. For the positions that we measure on images (SDSS, MegaCam, Pan-STARRS1, and DECam), we therefore fit a separate transformation for each star we measure (i.e., the WD and each control star) rather than a single transformation for the whole field. In these fits, we weight the reference stars by $\exp(-d^2/2L^2)$, where $d$ is their distance from the star being measured and $L=90\arcsec$, so that the transformation is most accurate near that star. These local fits reduce the scatter of the control stars by 10 to 20\% for SDSS, MegaCam, and Pan-STARRS1.

Applying Equation~\ref{eq:transformation} to the WD yields its offset, $(\Delta\alpha^{*},\Delta\delta)$, from its DR4 position at J2017.5. That position is also the reference point of the {\it Gaia} DR4 epoch astrometry of the WD \citep{Hernandez2026}, so the ground-based offsets are in the same local coordinates as the {\it Gaia} epoch data.

We assign each ground-based measurement the same uncertainty in both coordinates: the robust scatter (1.48 times the median absolute deviation) of the residuals of reference stars within 0.75 mag of the WD in the same exposure from a single transformation for the whole field, with the right ascension and declination residuals pooled. These uncertainties thus include centroiding noise for a star of the WD's brightness in each filter and any distortion the astrometric solution leaves uncorrected. We use reference stars rather than the control stars because we chose the control stars to match the WD in $G$, and the WD is bluer than control stars: in a given band, they are up to a magnitude brighter or fainter than the WD. We then test these uncertainties on the control stars, which do not enter the frame solution and whose positions we measure exactly as we measure the WD's. For Pan-STARRS1, CFHT, DECam, and ZTF, the scatter of the control stars about their {\it Gaia} positions agrees with their assigned uncertainties to within 7\%. For SDSS, it is $0.73\pm0.08$ times the assigned uncertainties, mainly because those uncertainties reflect the residuals of reference stars from a single transformation for the whole field, while the positions of the WD and the control stars come from local transformations, which reduce the scatter of the control stars in the SDSS images by 20\%. We therefore multiply the SDSS uncertainties by $f_{\rm SDSS}=0.73$ in the orbit fit (Table~\ref{tab:ground}). Errors that are common to many exposures do not average down when the exposures are combined. Such errors matter only for ZTF: the hundreds of ZTF exposures in a season share a systematic error of about 2\,mas, which we measure from the control stars. To account for this, we multiply the ZTF uncertainties by $f_{\rm ZTF}=1.8$, so that the uncertainty of a seasonal mean includes this floor (Appendix~\ref{sec:app_ztf}).

\begin{table*}[t]
\centering
\caption{Ground-based astrometry used in the orbit fit. $N_{\rm exp}$ is the number of exposures we use, $N_{\rm ref}$ and $N_{\rm ctrl}$ are the median numbers of {\it Gaia} reference stars and control stars per exposure, $\sigma$ is the median single-exposure uncertainty per coordinate before rescaling, and $f$ is the factor, calibrated with the control stars, by which we rescale $\sigma$ in the orbit fit. For ZTF, $f$ accounts for systematic errors that are common to the exposures in a season (Appendix~\ref{sec:app_ztf}).}
\label{tab:ground}
\begin{tabular}{lllrcccccc}
\toprule
Survey & Dates & Bands & $N_{\rm exp}$ & Pixel scale ($''$) & Positions from & $N_{\rm ref}$ & $N_{\rm ctrl}$ & $\sigma$ (mas) & $f$ \\
\midrule
SDSS & 2000 -- 2004 & $r,i$ & 6 & 0.396 & images & 43 & 20 & 12 & 0.73 \\
CFHT MegaCam & 2008 & $r$ & 3 & 0.185 & images & 27 & 25 & 3 & 1.0 \\
Pan-STARRS1 & 2010 -- 2014 & $g,r,i,z,y$ & 41 & 0.25 & images & 43 & 23 & 16 & 1.0 \\
DECam & 2016 -- 2025 & $g,r,i,z$ & 11 & 0.263 & images & 43 & 21 & 13 & 1.0 \\
ZTF & 2018 -- 2026 & $g,r,i$ & 3,479 & 1.01 & catalog & 89 & 14 & 33 & 1.8 \\
\bottomrule
\end{tabular}
\end{table*}

\subsubsection{Chromatic refraction}
\label{sec:dcr}

Atmospheric refraction is stronger at shorter wavelengths \citep[e.g.][]{Filippenko1982}. Within a given bandpass, the light from the WD has a shorter effective wavelength than that from the redder reference stars, so the WD appears displaced toward the zenith relative to the frame they define. We model the displacement in exposure $j$ as
\begin{equation}
\begin{pmatrix}\Delta\alpha^{*}_{{\rm refr},j}\\ \Delta\delta_{{\rm refr},j}\end{pmatrix} = \kappa_b\,\frac{p}{p_0}\,\tan z_j \begin{pmatrix}\sin q_j\\ \cos q_j\end{pmatrix},
\label{eq:dcr}
\end{equation}
where $z_j$ is the zenith distance of the WD, $q_j$ is the parallactic angle, $p/p_0$ is the mean atmospheric pressure at the observatory relative to sea level (0.72 for Apache Point, 0.61 for Maunakea, 0.70 for Haleakal\=a, 0.78 for Cerro Tololo, and 0.82 for Palomar), and $\kappa_b$ is a free coefficient for band $b$. We compute $z_j$ and $q_j$ from the position of the WD, the latitude and longitude of the observatory, and the local sidereal time at the midpoint of the exposure, which we take from \texttt{astropy}. We add this displacement to the predicted position of the WD in each ground-based exposure (Equation~\ref{eq:ground_model}). Because every survey observes essentially the same reference stars, we use one coefficient per band for all surveys, neglecting small differences between their filters. The coefficients for $g$, $r$, $i$, and $z$ are free parameters of the joint fit (Section~\ref{sec:astrometric_fit}).

The fit yields $\kappa_g=78\pm3$ mas, $\kappa_r=25\pm2$ mas, $\kappa_i=18\pm4$ mas, and $\kappa_z=-3\pm4$ mas. The correction is thus largest in $g$, where it is about 30 mas for a typical ZTF or Pan-STARRS1 exposure and about 100 mas for DECam (given higher airmass), and it decreases toward longer wavelengths, as expected. The coefficients are well-determined because the ZTF exposures span a wide range of zenith distance and parallactic angle within each season, separating refraction from the motion of the WD.

\begin{figure*}[t]
\centering
\includegraphics[width=0.9\textwidth]{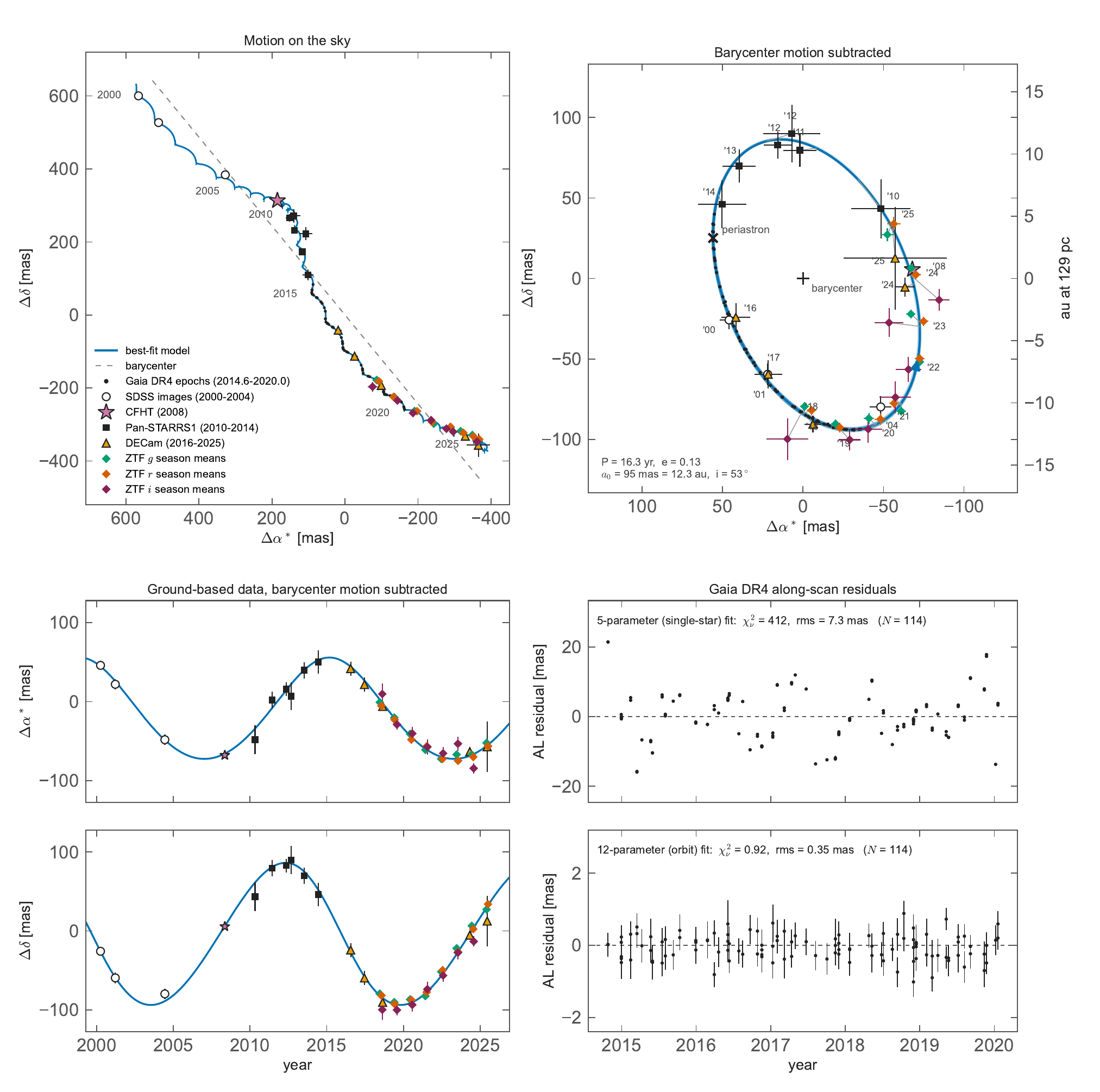}
\caption{Astrometric orbit of Gaia BH27 from a joint fit of {\it Gaia}  and ground-based astrometry. Top left: motion of the WD on the sky. Blue curve shows the best-fit model, while the dashed line shows the motion of the barycenter. For ground-based datasets with multiple images, we average by season and band for visualization only. Top right: the photocenter orbit with parallax and proper motion removed. Thin blue curves show 40 posterior samples; gray lines connect each measurement to the model at the same time. Labels indicate the year of each observation. Bottom left: right ascension and declination of the ground-based data versus time, with barycenter motion subtracted. Bottom right: along-scan residuals of the {\it Gaia} DR4 epoch astrometry from a single-star (5-parameter) model and from the orbit (12-parameter) model. The orbit provides an excellent fit, with reduced $\chi^2 = 0.92$. }
\label{fig:astrometry}
\end{figure*}

\subsection{Joint astrometric fit}
\label{sec:astrometric_fit}

We jointly fit the {\it Gaia} and ground-based astrometry with a Keplerian orbital model. Let $t$ be the time since J2017.5. Relative to the {\it Gaia} DR4 position of the WD at J2017.5, which is the reference point of both its epoch astrometry and the ground-based offsets (Section~\ref{sec:app_frame}), the displacement of the WD on the sky is
\begin{align}
\Delta\alpha^{*}(t) &= \Delta\alpha^{*}_{0} + \mu_{\alpha}^{*}\,t + \varpi\,\Pi_{\alpha}(t) + B\,\mathcal{X}(t) + G\,\mathcal{Y}(t), \label{eq:model_ra}\\
\Delta\delta(t) &= \Delta\delta_{0} + \mu_{\delta}\,t + \varpi\,\Pi_{\delta}(t) + A\,\mathcal{X}(t) + F\,\mathcal{Y}(t). \label{eq:model_dec}
\end{align}
Here $(\Delta\alpha^{*}_{0},\Delta\delta_{0})$ is the position of the barycenter of the binary at J2017.5, $(\mu_{\alpha}^{*},\mu_{\delta})$ is its proper motion, $\varpi$ is the parallax, and $(\Pi_{\alpha},\Pi_{\delta})$ are the parallax factors. We calculate $\Pi_{\alpha}$ and $\Pi_{\delta}$ using the position of the Earth at the midpoint of each exposure, which we calculate with \texttt{astropy}.
The last two terms in Equations~\ref{eq:model_ra} and \ref{eq:model_dec} describe the Keplerian orbit, with $\mathcal{X}=\cos E-e$ and $\mathcal{Y}=\sqrt{1-e^{2}}\sin E$. The eccentric anomaly $E$ follows from Kepler's equation, $E-e\sin E=2\pi(t-T_p)/P_{\rm orb}$, where $P_{\rm orb}$ is the orbital period, $e$ is the eccentricity, and $T_p$ is the periastron time. $A$, $B$, $F$, and $G$ are the Thiele-Innes constants, which are functions of the photocenter semi-major axis $a_0$, the inclination $i$, the position angle of the ascending node $\Omega$, and the argument of periastron $\omega$ \citep{Thiele1883, vandenBos1926}. We assume that the companion is dark, so that the photocenter traces the WD.

The {\it Gaia} epoch astrometry constrains the position only in the along-scan direction. For epoch $i$, observed at time $t_i$ with scan angle $\psi_i$, the predicted along-scan displacement is
\begin{equation}
\eta_{\rm mod}(t_i) = \Delta\alpha^{*}(t_i)\sin\psi_i + \Delta\delta(t_i)\cos\psi_i.
\label{eq:eta_model}
\end{equation}
Each ground-based exposure constrains both coordinates. The predicted position in ground-based exposure $j$ is
\begin{equation}
\begin{pmatrix}\Delta\alpha^{*}_{{\rm mod},j}\\ \Delta\delta_{{\rm mod},j}\end{pmatrix} =
\begin{pmatrix}\Delta\alpha^{*}(t_j)\\ \Delta\delta(t_j)\end{pmatrix} + \mathbf{r}_j,
\label{eq:ground_model}
\end{equation}
where $\mathbf{r}_j$ is the displacement due to chromatic refraction (Equation~\ref{eq:dcr}).

The log-likelihood is
\begin{align}
\ln\mathcal{L} = &-\frac{1}{2}\sum_{i=1}^{N_{\rm G}}\frac{\left[\eta_i-\eta_{\rm mod}(t_i)\right]^{2}}{\sigma_{\eta,i}^{2}} \nonumber\\
&-\frac{1}{2}\sum_{j=1}^{N_{\rm gr}}\frac{\left(\Delta\alpha^{*}_{j}-\Delta\alpha^{*}_{{\rm mod},j}\right)^{2}+\left(\Delta\delta_{j}-\Delta\delta_{{\rm mod},j}\right)^{2}}{\left(f_{s}\,\sigma_{j}\right)^{2}},
\label{eq:lnL}
\end{align}
The first sum runs over the $N_{\rm G}=114$ {\it Gaia} epochs, with measured along-scan displacements $\eta_i$ and uncertainties $\sigma_{\eta,i}$ (Section~\ref{sec:gaia_data}). The second runs over the $N_{\rm gr}=3{,}538$ ground-based positions, with measured offsets $(\Delta\alpha^{*}_{j},\Delta\delta_{j})$ and uncertainties $\sigma_j$ per coordinate (Section~\ref{sec:app_frame}), where $f_s$ is the factor by which we rescale the uncertainties of survey $s$ (0.73 for SDSS, 1.8 for ZTF, and 1.0 for the other surveys; Table~\ref{tab:ground}). We treat the two coordinates of an exposure as independent. %

The model has 16 free parameters. Three of them, $P_{\rm orb}$, $e$, and $T_p$, enter nonlinearly. The other 13 are linear: the five astrometric parameters of the barycenter, the four Thiele-Innes constants, and the four refraction coefficients. We adopt a flat prior on $\ln P_{\rm orb}$ and flat priors on all other parameters. We marginalize over the linear parameters analytically, sample the marginal posterior of $(\ln P_{\rm orb}, e, T_p)$ with \texttt{emcee} \citep{Foreman-Mackey2013}, and for each sample draw the linear parameters from their conditional posterior, which is a multivariate Gaussian.

For a dark companion, $a_1=a_0/\varpi$ is the semi-major axis of the WD's orbit about the barycenter, and the astrometric mass function is
\begin{equation}
f_m = \frac{M_2^{3}}{\left(M_1+M_2\right)^{2}} = \left(\frac{a_1}{\rm au}\right)^{3}\left(\frac{P_{\rm orb}}{\rm yr}\right)^{-2} M_\odot.
\label{eq:fm}
\end{equation}
We add the zero-point correction of $+0.053$ mas to the best-fit parallax \citep{Lindegren2026} and solve Equation~\ref{eq:fm} for the companion mass $M_2$ for each sample, drawing the mass of the WD from a Gaussian with $M_1=1.10\pm0.05\,M_\odot$ (Section~\ref{sec:wd}).

Figure~\ref{fig:astrometry} shows the results of the astrometric fit, and Table~\ref{tab:system} lists the constraints for several combinations of input data. The astrometry spans 1.6 orbital periods and tightly constrains the orbit. We infer an orbital period $P_{\rm orb}=5945\pm28$ d (16.3 yr), eccentricity $e=0.130\pm0.005$, inclination $i=52.6\pm0.3$ deg, and orbital semi-major axis $a_0=95.1\pm0.6$ mas, corresponding to $a_1=12.30\pm0.14$ au. The mass function is $f_m=7.03\pm0.24\,M_\odot$, and the companion mass is $M_2=8.88\pm0.26\,M_\odot$. The model fits the {\it Gaia} data well, with $\chi^2=94$ for the 114 epochs and an rms residual of 0.35 mas. For the ground-based data, the total $\chi^2$ is 5.1 for the 12 SDSS coordinates, 0.5 for the 2 from CFHT, 84 for the 82 from Pan-STARRS1, 9.7 for the 22 from DECam, and 2,459 for the 6,958 from ZTF. The low value for ZTF, $\chi^2/N=0.35$, is a consequence of the error inflation: $f_{\rm ZTF}=1.8$ accounts for a systematic error that is shared by all exposures in a season and so does not appear in their scatter about the seasonal mean, which their uninflated uncertainties already describe ($\chi^2/N=1.14$ without the inflation). The seasonal means of the WD in each band, whose uncertainties the inflation is meant to set, give $\chi^2=28$ for 44 ZTF seasonal coordinates. We conclude that the ground-based uncertainties are reasonable or slightly conservative.

\subsection{Rotational modulation and light-travel time}
\label{sec:ZTF}

\begin{figure*}
\centering
\includegraphics[width=\textwidth]{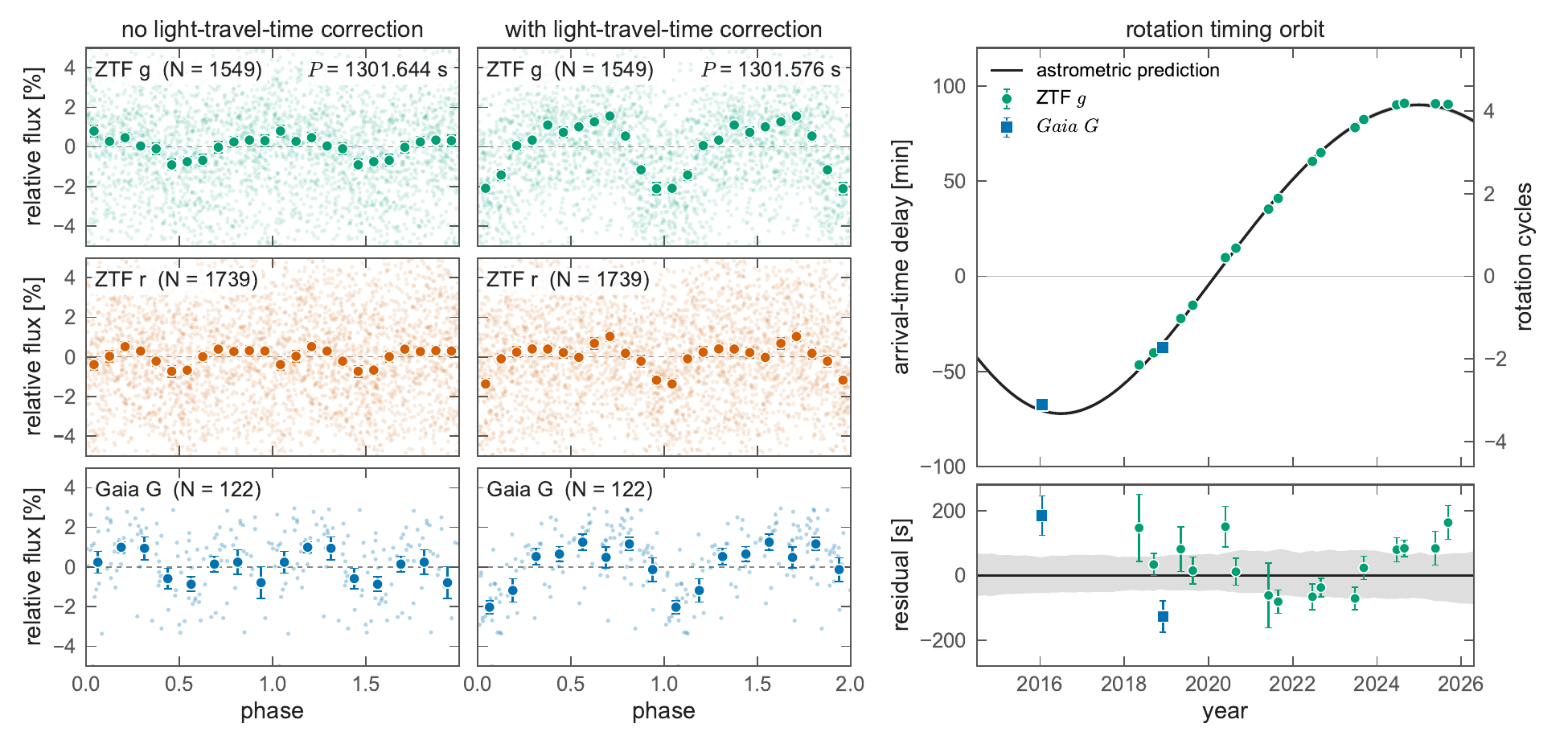}
\caption{Rotational modulation of the WD and its light-travel delay. Left and middle panels show light curves from ZTF  and {\it Gaia} phased to the most significant period. In the left panels, the light curve uses timestamps in a solar system barycentric frame. Periodic modulation is evident, but its amplitude is low. In the middle panel, we correct for light travel time delays predicted by the astrometric orbit. This removes orbital smearing and produces a higher variability amplitude. Right panel shows arrival-time delays of the modulation in a barycentric frame. Black curve and gray band show the prediction of the astrometric orbit. The observed time delays are in good agreement with the astrometric prediction. Small but coherent residuals are evident in the bottom right panel; these may trace slow changes in light curve shape.}
\label{fig:rotation}
\end{figure*}

Analyzing the system's ZTF light curve, we found evidence for rotational modulation in the WD. The light curve has  3479 clean exposures across the $g$, $r$, and $i$ bands between 2018 March and 2026 February, almost all in field 635. We converted all times to barycentric dynamical time (BJD$_{\rm TDB}$) and searched for periodicity using a Lomb--Scargle periodogram. This revealed a weak but significant modulation with a period of 21.7 minutes, which is present in both the $g$ and $r$ bands. We recovered the same period in the {\it Gaia} DR4 $G$-band light curve \citep{GaiaCollaboration2026} (Figure~\ref{fig:rotation}, left panels).

The light-travel time across the WD's orbit is $a_1\sin i/c=81.3\pm1.0$\,min (Table~\ref{tab:system}). Between 2018 and 2025, the astrometric orbit predicts a Rømer delay of more than 2\,h, or rotation 6.6 cycles, which will smear out the rotational modulation if it is not corrected. Therefore, we correct the ZTF and {\it Gaia} light curves for the delay predicted by the astrometric orbit, adopting the inclination sign that maximizes the recovered variability amplitude. After this correction, the rotational modulation in the light curve is highly significant, with a semi-amplitude of $\approx 2\%$ in the $g$ band and a period $P=21.6929$\,min (Figure~\ref{fig:rotation}, middle panels). The uncertainty in this period is dominated by uncertainty in the orbit: propagating the posterior from the joint astrometric fit, we find $P=1301.576\pm0.001$\,s.

In the right panel of Figure~\ref{fig:rotation}, we split each ZTF season in half and measure a delay time for each separately. We measure this by fitting the full, corrected light curve with a sinusoidal model containing the fundamental frequency and its first harmonic, and comparing this model to the data without an orbital correction. We make the same calculation for the {\it Gaia} data but only split it in half due to its smaller number of datapoints. The arrival times are in good agreement with predictions of the astrometric model, validating the orbit in a way that is completely independent of the astrometry.

To compare the physical size of the orbit implied by rotation timing to that implied by astrometry, we fit the ZTF $g$ and {\it Gaia} arrival times with the astrometrically-predicted delay multiplied by a free scaling factor $f$, adding a jitter of 77\,s in quadrature to the uncertainties to obtain $\chi^2_\nu = 1$. The inferred factor is $f = 0.94\pm0.03$: the timing implies $a_1\sin i/c=76.5\pm2.5$\,min, compared with $81.3\pm1.0$\,min from the astrometry. If we add a spin period derivative to the fit, the jitter drops to 26\,s and the best-fit factor is $f=0.98\pm0.02$. However, the best-fit period derivative, $\dot P=(2.8\pm0.7)\times10^{-11}$, then implies a characteristic age $P/\left(2\dot{P}\right)\approx0.75$\,Myr, which is much less than the WD's $\approx 0.7$\,Gyr cooling age (Section~\ref{sec:cmd}). We thus attribute the excess scatter to slow changes in the shape of the light curve, which might result from changes in spot morphology. A fit to the unbinned ZTF $g$, $r$, and $i$ and {\it Gaia} light curves, rather than to binned arrival times, with a separate two-harmonic template in each band and a random time offset in each half-season that is shared by all bands, gives a consistent $f=0.94\pm0.02$.

The period, shape, and color-dependent variability amplitude of the light curve are typical of rotating magnetic WDs with inhomogeneous surfaces \citep[e.g.][]{Ferrario2015}. Indeed, the spectrum of Gaia BH27 shows that the object is magnetic, with a surface field of a few MG (Section~\ref{sec:specresults}). We discuss the reason for the WD's magnetism and rapid rotation further in Section~\ref{sec:formation}.

\subsection{Constraints from different datasets}
\label{sec:diff_datasets}
\begin{figure*}[t]
\centering
\includegraphics[width=0.8\textwidth]{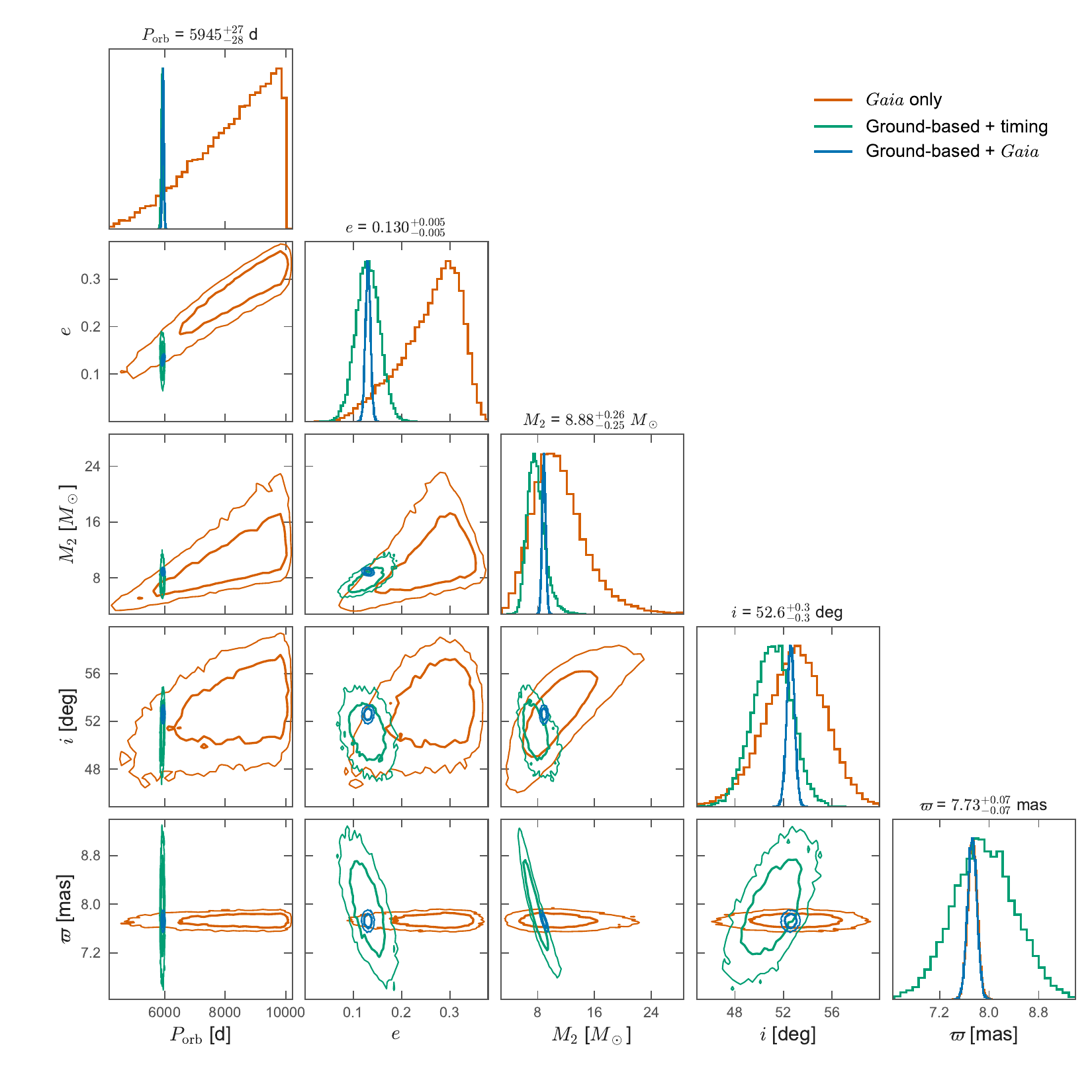}
\caption{Posterior distributions of the orbital period, eccentricity, companion mass, inclination, and parallax from the {\it Gaia} DR4 epoch astrometry alone (orange), the ground-based astrometry together with the arrival times of the rotational modulation (green), and the ground-based and {\it Gaia} astrometry together (blue). Contours enclose 68\% (thick) and 95\% (thin) of the samples. In the {\it Gaia}-only fit, the period runs up against the upper bound of its prior, $10^4$\,d. The ground-based fit uses no {\it Gaia} data except the reference frame and no prior on the parallax. Its parallax comes from comparing the angular size of the orbit with its size in light-travel time, and its companion mass is strongly anticorrelated with the parallax. The {\it Gaia}-only and joint parallax distributions coincide. The companion mass marginalizes over $M_1=1.10\pm0.05\,M_\odot$. Titles give the median and the 16th and 84th percentiles of the joint fit.}
\label{fig:corner}
\end{figure*}

We now explore the consistency of constraints on Gaia BH27's orbit from several independent datasets. Constraints from the fits described below are listed in Table~\ref{tab:system} and shown in Figure~\ref{fig:corner}.

The orange contours in Figure~\ref{fig:corner} show constraints from the {\it Gaia} astrometry alone (Section~\ref{sec:discovery}). As in the other fits, we marginalize over the linear parameters and adopt a prior flat in $\ln P_{\rm orb}$, here between $10^{3}$ and $10^{4}$\,d. The DR4 data cover less than a third of the orbit, so they constrain the orbital period only from below: $\chi^2$ changes by less than 2 between $P_{\rm orb}=6000$\,d and several $10^4$\,d. At longer periods, the Thiele-Innes constants are also less tightly constrained, so with flat priors on them, longer periods carry more posterior weight. The posterior therefore rises toward the upper bound of the prior; without that bound, it would extend to periods of several $10^4$\,d. A wide range of companion masses are possible, although all have $M_2 \gtrsim 2\,M_\odot$.

Green contours in Figure~\ref{fig:corner} show constraints from ground-based data and rotation timing alone; these constraints are essentially independent of the {\it Gaia} astrometry.\footnote{``Essentially'' because the ground-based astrometry is still registered to the {\it Gaia} reference frame.} Even the parallax is well-measured, with a best-fit value of $\varpi=7.91\pm0.51$\,mas, consistent with the {\it Gaia} value of $7.73\pm0.07$\,mas. This constraint is possible because ground-based astrometry measures the angular size of the WD's orbit, while rotation timing measures its physical size, and the two quantities are related by distance.\footnote{Ground-based astrometry alone, without the timing constraint, yields a parallax of $\varpi=7.7\pm1.5$\,mas.}

Finally, the blue contours in Figure~\ref{fig:corner} show results of the joint {\it Gaia} + ground-based astrometry fit. The high precision of the {\it Gaia} astrometry significantly tightens constraints on the eccentricity, inclination, and companion mass. However, all three sets of constraints are consistent with one another.

To test whether the joint fit depends on any one ground-based survey, we repeat it five times, excluding one survey each time (Table~\ref{tab:leave_one_out}). The best-fit $P_{\rm orb}$, $e$, and $M_2$ in each case differ from those of the full fit by at most 0.6 times their uncertainties without that survey, so no single survey drives the solution. SDSS is most important for the period: without it, the data begin in 2008 and span only 1.1 orbits, and the uncertainty in $P_{\rm orb}$ grows by a factor of 3.8. The uncertainty in $M_2$ grows only by a factor of 1.3, because the errors in $P_{\rm orb}$ and $a_0$ become strongly correlated and partly cancel in Equation~\ref{eq:fm}. Removing the single CFHT position increases the uncertainty in $P_{\rm orb}$ by a factor of 1.3. Removing ZTF increases the uncertainty in $e$ by a factor of 1.6, but it changes $M_2$ by less than $0.1\,M_\odot$, so our conclusions are not sensitive to our treatment of systematic errors in the ZTF data (Appendix~\ref{sec:app_ztf}). Removing Pan-STARRS1 or DECam has little effect.

\begin{table}
\centering
\caption{Basic properties of Gaia BH27. Uncertainties are $1\sigma$ (16th and 84th percentiles). The parallax and proper motion are from a joint fit to the ground-based and {\it Gaia} astrometry, and the parallax includes a zero-point correction of $+0.053$ mas \citep{Lindegren2026}. The orbital elements describe the orbit of the photocenter, which traces the WD. We compare constraints from all the astrometry (3rd block), {\it Gaia} alone (4th block), and the ground-based astrometry together with the timing of the rotational modulation, without {\it Gaia} data (5th block).}
\label{tab:system}
\setlength{\tabcolsep}{3.5pt}
\begin{tabular}{@{}lll@{}}
\toprule
\multicolumn{3}{l}{\bf Properties of the unresolved source} \\
Right ascension (J2017.5) & $\alpha$ [deg] & 264.28527987 \\
Declination (J2017.5) & $\delta$ [deg] & 24.33983412 \\
Apparent magnitude & $G$ [mag] & 17.95 \\
Color & $G_{\rm BP}-G_{\rm RP}$ [mag] & $-0.27$ \\
Parallax & $\varpi$ [mas] & $7.73\pm0.07$ \\
Distance & $d$ [pc] & $129.4\pm1.3$ \\
Proper motion in RA & $\mu_\alpha^*$ [mas\,yr$^{-1}$] & $-32.56\pm0.15$ \\
Proper motion in Dec & $\mu_\delta$ [mas\,yr$^{-1}$] & $-39.65\pm0.15$ \\
Tangential velocity & $v_\perp$ [km\,s$^{-1}$] & $31.5\pm0.3$ \\
Extinction & $E(B-V)$ [mag] & $0.01$ \\
\midrule
\multicolumn{3}{l}{\bf Parameters of the white dwarf} \\
Spectral type & & DQH \\
Effective temperature & $T_{\rm eff}$ [K] & $16{,}260\pm340$ \\
Surface gravity & $\log g$ [cgs] & $8.83\pm0.04$ \\
Radius & $R$ [$R_\odot$] & $0.00673\pm0.00020$ \\
Mass & $M_1$ [$M_\odot$] & $1.10\pm0.05$ \\
Carbon abundance & $\log({\rm C/H})$ & $1.79\pm0.06$ \\
Dipole field strength & $B_{\rm p}$ [MG] & $3.43\pm0.10$ \\
Dipole offset & $a_z$ [$R$] & $0.40\pm0.04$ \\
Median surface field & $B_{\rm med}$ [MG] & $\approx2.2$ \\
Rotation period & $P_{\rm rot}$ [s] & $1301.576\pm0.001$ \\
\midrule
\multicolumn{3}{l}{\bf Parameters of the orbit (ground-based + {\it Gaia})} \\
Orbital period & $P_{\rm orb}$ [d] & $5945\pm28$ \\
 & $P_{\rm orb}$ [yr] & $16.28\pm0.07$ \\
Photocenter semi-major axis & $a_0$ [mas] & $95.1\pm0.6$ \\
WD orbit semi-major axis & $a_1$ [au] & $12.30\pm0.14$ \\
Semi-major axis & $a$ [au] & $13.83\pm0.13$ \\
Eccentricity & $e$ & $0.130\pm0.005$ \\
Inclination & $i$ [deg] & $52.6\pm0.3$ \\
Periastron time & $T_p$ [JD] & $2457104\pm41$ \\
Ascending node angle & $\Omega$ [deg] & $201.9\pm0.4$ \\
Argument of periastron & $\omega$ [deg] & $237.6\pm2.8$ \\
Astrometric mass function & $f_m$ [$M_\odot$] & $7.03\pm0.24$ \\
Companion mass & $M_2$ [$M_\odot$] & $8.88\pm0.26$ \\
Predicted RV semi-amplitude & $K_1$ [km\,s$^{-1}$] & $18.0\pm0.2$ \\
\midrule
\multicolumn{3}{l}{\bf Parameters of the orbit ({\it Gaia} only)} \\
Orbital period & $P_{\rm orb}$ [d] & $8470^{+1100}_{-1690}$ \\
Eccentricity & $e$ & $0.27^{+0.05}_{-0.08}$ \\
Inclination & $i$ [deg] & $53.0^{+2.4}_{-2.5}$ \\
Parallax & $\varpi$ [mas] & $7.72\pm0.08$ \\
Companion mass & $M_2$ [$M_\odot$] & $10.7^{+4.0}_{-3.1}$ \\
\midrule
\multicolumn{3}{l}{\bf Parameters of the orbit (ground-based + timing)} \\
Orbital period & $P_{\rm orb}$ [d] & $5922\pm34$ \\
Eccentricity & $e$ & $0.130\pm0.024$ \\
Inclination & $i$ [deg] & $51.1\pm1.6$ \\
Parallax & $\varpi$ [mas] & $7.91\pm0.51$ \\
Companion mass & $M_2$ [$M_\odot$] & $7.7^{+1.3}_{-1.1}$ \\
\bottomrule
\end{tabular}
\end{table}

\begin{table}
\centering
\caption{Sensitivity of the joint {\it Gaia} + ground-based orbit to each ground-based survey. Each row lists constraints from a fit that excludes one survey and is otherwise identical to the fit to all the astrometry, which the first row repeats from Table~\ref{tab:system}. Uncertainties are $1\sigma$.}
\label{tab:leave_one_out}
\begin{tabular}{lccc}
\toprule
Excluded survey & $P_{\rm orb}$ [d] & $e$ & $M_2$ [$M_\odot$] \\
\midrule
none & $5945\pm28$ & $0.130\pm0.005$ & $8.88\pm0.26$ \\
SDSS & $6008\pm105$ & $0.135\pm0.009$ & $9.08\pm0.34$ \\
CFHT MegaCam & $5963\pm37$ & $0.131\pm0.006$ & $8.76\pm0.28$ \\
Pan-STARRS1 & $5941\pm28$ & $0.128\pm0.005$ & $8.93\pm0.26$ \\
DECam & $5944\pm28$ & $0.130\pm0.005$ & $8.90\pm0.26$ \\
ZTF & $5956\pm35$ & $0.135\pm0.009$ & $8.80\pm0.29$ \\
\bottomrule
\end{tabular}
\end{table}

\section{Properties of the white dwarf}
\label{sec:wd}

\subsection{DESI spectrum}
\label{sec:DESI}

The Dark Energy Spectroscopic Instrument (DESI; \citealt{DESI2016a, DESI2016b}) observed the WD as a Milky Way Survey target during bright time, in a single 821\,s exposure on 2021 May 31, and its spectrum is part of DESI DR1 \citep{DESI2025}. The coadded spectrum covers 3600--9800\,\AA\ at a resolution $R\approx2000$--5500, with a S/N of $\approx16$ per 0.8\,\AA\ pixel at 5000\,\AA. The spectrum (Figure~\ref{fig:spectrum}) is quite unusual for a WD: its strongest features are  C\,{\sc i} and C\,{\sc ii} absorption lines, together with H$\alpha$. The lines are all rather weak, and several appear to be split into multiple components, suggesting broadening by a magnetic field. No He lines are detected.

\citet{Kilic2026} analyzed the spectrum as part of their study of hot WDs in DESI DR1, classifying the star as a magnetic DQ (DQH). They used the {\it Gaia} DR3 single-star parallax ($8.14\pm0.20$\,mas), which places the star at a $\simeq5\%$ smaller distance than our orbital solution, together with broadband photometry in an iterative photometric/spectroscopic analysis. From the photometric fit and a WD mass--radius relation, they inferred $T_{\rm eff}=19{,}317\pm832$ K, $\log g=9.024\pm0.043$, and $M_{\rm WD}=1.200\pm0.021\,M_\odot$. In their spectroscopic fit, they fixed $\log g$ to the photometric value and let $T_{\rm eff}$ and C/H vary, finding $T_{\rm eff}=17{,}664$ K and $\log({\rm C/H})=1.70$. Because their DQ atmosphere grid did not include magnetic models, they used non-magnetic C+H models. Their best-fit model contains the strongest lines present in the observed spectrum, but it predicts narrow, deep line cores that do not fit the observed spectrum well. We revisit the fit here in light of the object's magnetic nature and revised parallax.

\subsubsection{Model atmospheres}
\label{sec:models}

We analyze the spectrum with models computed with the warm and hot DQ module of \textsc{OpenWD}, an open-source code for WD atmospheres and spectra.\footnote{\url{https://github.com/kareemelbadry/OpenWD}} Both C and H contribute to the equation of state, opacity, and free electron budget. \citet{ElBadry2026OpenWD} describe the physics and numerics in detail.

We adapted the treatment of magnetism in \textsc{OpenWD}'s DAH module to model magnetic DQs. We assume that the field suppresses convection, as expected above $\approx50$\,kG \citep{Tremblay2015}. At field strengths of a few MG, Zeeman splitting is comparable to the fine-structure splitting of many carbon terms \citep{Garstang1977}, so we compute the Zeeman patterns of the carbon lines without assuming either the weak-field or the Paschen--Back limit, and include the quadratic Zeeman shift. For the Balmer lines, we use the calculations of \citet{Schimeczek2014}. We model the field as an offset dipole \citep[e.g.][]{Ferrario2015, Hardy2023} with polar field strength $B_{\rm p}$, inclination $i$ of the dipole axis to the line of sight, and displacement $a_z$ of the dipole along its own axis in units of the stellar radius. Following \citet{Vera-Rueda2024}, $B_{\rm p}$ is the polar field without the offset, and for $a_z>0$ the near pole has the stronger field. We integrate the emergent intensity over the visible disk.

\subsubsection{Fitting procedure}
\label{sec:specfit}

Since \citet{Kilic2026} already provides a rough estimate of the WD's atmospheric parameters, we calculated a small grid of models in the vicinity of their best-fit solution, and subsequently interpolated between these models to fit the DESI spectrum. We computed atmospheres on a grid of $T_{\rm eff}=15{,}000$, $16{,}000$, and $17{,}000$\,K, $\log g=8.7$--$9.0$ in steps of 0.1, and $\log({\rm C/H})=1.45$--$2.20$ in steps of 0.25 (48 atmospheres total). For each model, we computed spectra for 450 offset-dipole geometries with $B_{\rm p}=2.0$--$4.4$\,MG in steps of 0.2\,MG, $i=0$--$90^\circ$ in steps of $15^\circ$, and $a_z=0$--0.5 in steps of 0.1.

Synthetic photometry of the DESI spectrum deviates smoothly from SDSS $ugriz$ \citep{York2000} and Pan-STARRS1 $grizy$ \citep{Chambers2016} photometry, from $+7.5\%$ at 4700\,\AA\ to $-2.6\%$ at 8700\,\AA, likely due to imperfect flux calibration. We tested two different solutions to this offset: (a) rescaling the spectrum with a first-order polynomial that minimizes the offset between the photometry and the spectrum, and (b) using the DESI calibration and multiplying the predicted spectrum by a first order polynomial tilt that is optimized during the fit.

We fit the spectrum and photometry jointly in absolute flux. The predicted flux at Earth is
\begin{equation}
f_\lambda = \left(R\,\varpi\right)^2 F_\lambda\,10^{-0.4A_\lambda},
\label{eq:absflux}
\end{equation}
where $F_\lambda(T_{\rm eff}, \log g, {\rm C/H}, B_{\rm p}, i, a_z)$ is the interpolated surface flux, $\varpi$ is the parallax, and $A_\lambda$ is the extinction. We use the temperature-dependent mass-radius relation of \citet{Bedard2020} for C/O cores with thin hydrogen layers, which predicts the radius $R$ and surface gravity $\log g$ as functions of $T_{\rm eff}$ and mass $M_{\rm WD}$. The free parameters are thus $T_{\rm eff}$, $M_{\rm WD}$, C/H, and the three dipole parameters. We place a Gaussian prior on the parallax from the orbital solution ($7.73\pm0.07$\,mas; Table~\ref{tab:system}) and adopt $E(B-V)=0.01$ \citep{Edenhofer2024} with the extinction law of \citet{Fitzpatrick1999}. We interpolate the model spectra linearly in $\log F_\lambda$ in $T_{\rm eff}$, $\log g$, and C/H, convolve them with the DESI line-spread function, and Doppler shift them to $+100\,{\rm km\,s^{-1}}$. We mask telluric bands and residuals of bright sky lines, and adopt a 0.03\,mag systematic floor for the photometric uncertainties.

\begin{figure*}
\centering
\includegraphics[width=\textwidth]{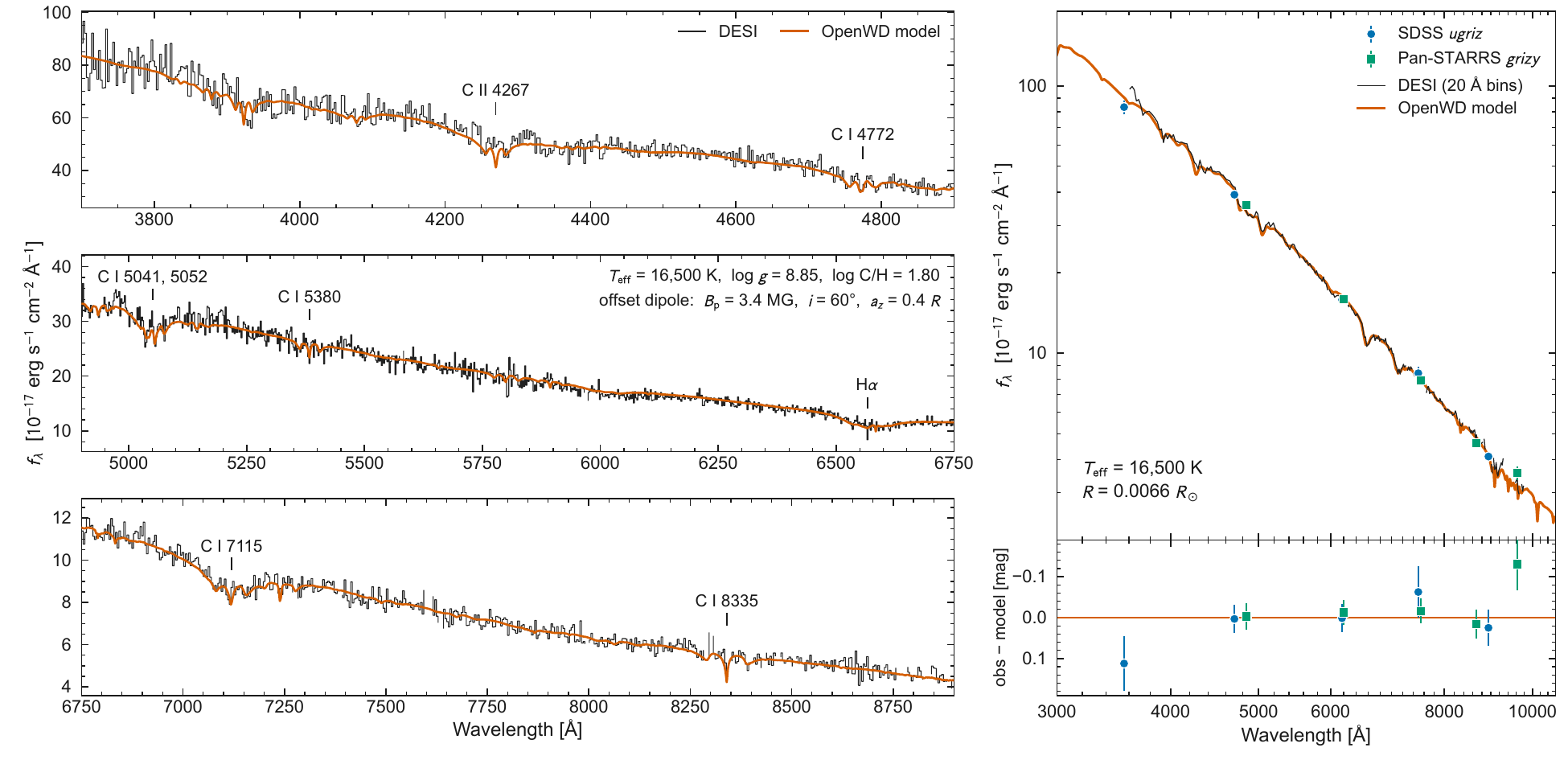}
\caption{Left: DESI spectrum of Gaia BH27 (black) and the best-fit magnetic C+H model (orange). Labels mark lines that are clearly detected. Right: spectral energy distribution. Points show SDSS and Pan-STARRS1 photometry, the thin black line shows the DESI spectrum in 20\,\AA\ bins. Bottom panel shows the photometric residuals. We find that the WD has a warm ($T_{\rm eff} \approx 16,500$\,K), carbon-dominated atmosphere, a high surface gravity $\log g \approx 8.85$, and a few-MG surface magnetic field.  }
\label{fig:spectrum}
\end{figure*}

\subsubsection{Results}
\label{sec:specresults}

Figure~\ref{fig:spectrum} compares the best-fit \textsc{OpenWD} model to the observed spectrum and SED. The fit is generally satisfactory, in that the model captures the main features present in the data. The largest residuals are in the core of C\,{\sc ii} $\lambda4267$, which is too deep in the model, as in the warm DQs tested by \citet{ElBadry2026OpenWD}. A Jupyter notebook with code to produce the \textsc{OpenWD} model can be found in the \textsc{OpenWD} GitHub repository.

The two fitting methods agree on the composition and the field geometry but differ somewhat in temperature: we obtain $T_{\rm eff}=16{,}520\pm60$\,K from the photometry-calibrated spectrum and $16{,}010\pm90$\,K with the tilt free. The difference thus mainly reflects the uncertainty in the flux calibration. Including uncertainties spanning both fitting methods, we obtain $B_{\rm p}=3.43\pm0.10$\,MG, $i=62\pm4^\circ$, and $a_z=0.40\pm0.04$, $T_{\rm eff}=16{,}260\pm340$\,K, $M_{\rm WD}=1.10\pm0.03\,M_\odot$, and $\log({\rm C/H})=1.79\pm0.06$  (Table~\ref{tab:system}). We inflate the WD's mass uncertainty to $0.05\,M_\odot$ to account for systematic uncertainties in the atmosphere and cooling models (for example, the WD could have either a CO or ONe core). Our best-fit mass is lower than the value found by \citet{Kilic2026}, $1.20\pm 0.02\,M_\odot$. This is likely due mostly to the smaller parallax of the orbital solution, which implies a larger radius.

Fitting the radial velocity (RV) with the other parameters fixed gives $\rm RV=96\pm35\,{\rm km\,s^{-1}}$. The uncertainty is calculated from the scatter among velocities inferred from individual lines. It is larger than the formal uncertainty of $14\,{\rm km\,s^{-1}}$, likely reflecting the imperfect line profiles in the magnetic model. The inferred mass and radius predict a gravitational redshift of $105\pm4\,{\rm km\,s^{-1}}$. Subtracting this and the WD's predicted orbital velocity at the time of the DESI observation ($+15\,{\rm km\,s^{-1}}$) implies a systemic RV of $\gamma=-24\pm35\,{\rm km\,s^{-1}}$.

\paragraph{The magnetic field}
Under the linear Zeeman effect, the separations of the $\sigma$ components of C\,{\sc ii} $\lambda4267$, C\,{\sc i} $\lambda\lambda4771$, 5052, and 7115, and H$\alpha$ imply $B\approx1.8$\,MG. A centered dipole ($a_z=0$, $B_{\rm p}=2.8$\,MG) fits with a similar field but fits worse than the offset dipole, mainly around C\,{\sc ii} $\lambda4267$, C\,{\sc i} $\lambda\lambda5041$--5052, and C\,{\sc i} $\lambda7115$. In the best-fit offset dipole, 63\% of the visible disk has $B<3$\,MG, with a median of 2.2\,MG, and this region produces the narrow Zeeman components. About a quarter of the disk, near the displaced pole, has $B=5$--16\,MG in this model. There the lines are spread over tens of \AA\ into broad, shallow absorption. The data constrain this high-field region only loosely: among geometries within $\Delta\chi^2=9$ of the best fit, the median field varies only from 2.1 to 2.3\,MG, but the mean ranges from 3.3 to 4.1\,MG and the maximum from 10 to 17\,MG. We note that the true field topology need not be a dipole, and likely varies over the visible surface. The DESI spectrum's 821\,s exposure averages over $\approx60\%$ of the 21.7\,min rotation period (Section~\ref{sec:ZTF}); higher-cadence spectroscopy is needed to resolve how the field varies over the WD's surface.

\subsection{Cooling age}
\label{sec:cmd}

\begin{figure*}
\centering
\includegraphics[width=\textwidth]{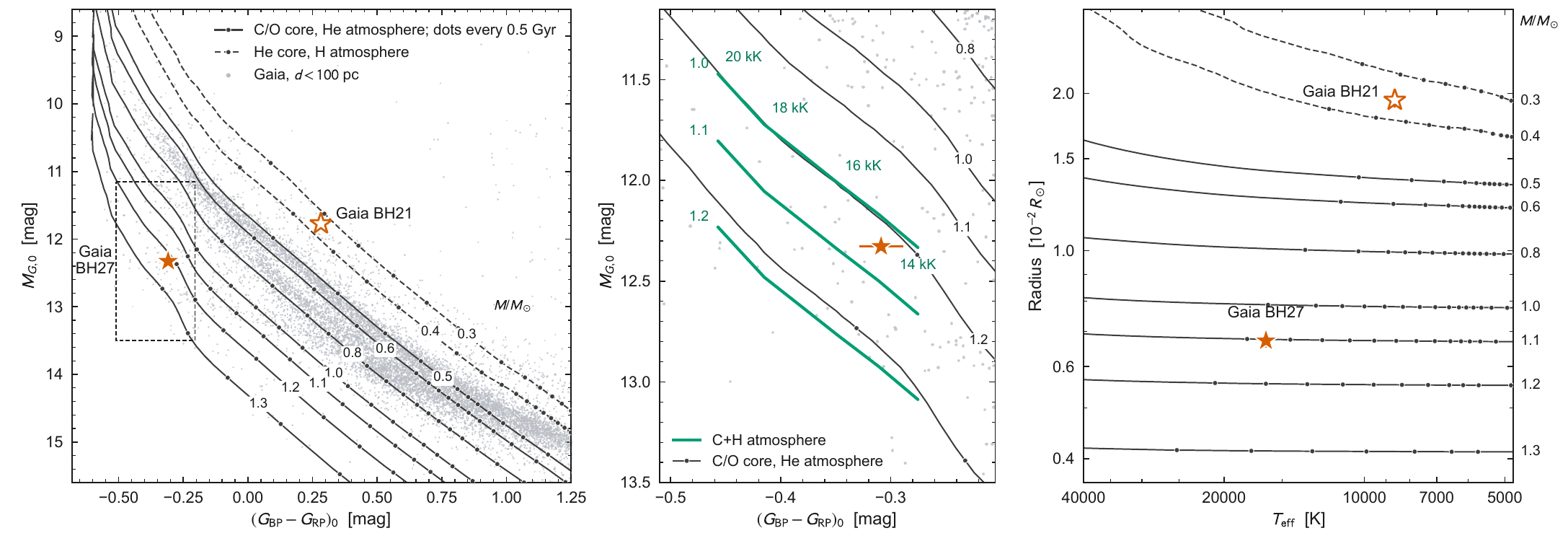}
\caption{Left: {\it Gaia} color--magnitude diagram of WDs within 100\,pc (gray), with Gaia BH27 (filled orange star) and Gaia BH21 (open orange star). Solid black lines show C/O-core cooling models from \citet{Bedard2020}. Dashed lines show the He-core models of \citet{Althaus2013}. Tracks are labeled by mass, and dots mark every 0.5\,Gyr of cooling. Middle: the same region, with tracks computed with the colors of our C+H atmosphere models (green; $\log({\rm C/H})=1.7$) and the radii of the same cooling sequences. Right: radius versus $T_{\rm eff}$, with the same cooling sequences. The implied cooling age of the WD is $\approx 0.7$ Gyr. The WD in Gaia BH21 has a much lower mass, implying formation through binary envelope stripping, and a cooling age of $\approx1$\,Gyr.}
\label{fig:cmd}
\end{figure*}

Figure~\ref{fig:cmd} compares Gaia BH27 to WDs within 100\,pc and to cooling models of \citet{Bedard2020} for C/O cores with thin hydrogen layers. Below $0.5\,M_\odot$, Figure~\ref{fig:cmd} shows He-core models from \citet{Althaus2013}. We use {\it Gaia} DR3 photometry for both Gaia BH27 and Gaia BH21, because the synthetic colors of the cooling models are on the DR3 system. BH27 lies on the blue edge of the cooling sequence, just above the ``Q branch''.

The cooling models provide synthetic colors only for pure-hydrogen and pure-helium atmospheres. With the helium-atmosphere colors, Gaia BH27's CMD position would imply $M\approx1.22\,M_\odot$ and $T_{\rm eff}\approx23{,}000$\,K. These values are biased, because a carbon-dominated atmosphere is significantly bluer than a helium atmosphere at the same $T_{\rm eff}$: at 16{,}000\,K, our C+H models have $G_{\rm BP}-G_{\rm RP}$ 0.15\,mag bluer than helium-atmosphere models. The middle panel of Figure~\ref{fig:cmd} shows tracks with the colors of our C+H models (Section~\ref{sec:models}) and the radii of the same cooling sequences. Our best-fit model predicts $M_{G,0}$ within 0.01\,mag of the observed value but predicts a $G_{\rm BP}-G_{\rm RP}$ color $\approx 0.05$ mag bluer than observed. Since the SDSS and Pan-STARRS1 colors are in better agreement with the predicted color, this tension may be related to the star's photometric variability. Taken at face value on the C+H tracks, the {\it Gaia} color would imply $M\approx1.05\,M_\odot$, within our adopted $1\sigma$ uncertainty.

The right panel of Figure~\ref{fig:cmd} shows radius and effective temperature, which do not depend on synthetic colors. Here, Gaia BH27 falls on the 1.1\,$M_\odot$ track. At the measured $T_{\rm eff}$ and mass, cooling models with thin and thick hydrogen layers predict cooling ages of 0.72 and 0.67\,Gyr, respectively. Of course, if the WD formed in a merger, its cooling age measures only the time since the merger, and the true total age could be significantly larger \citep[e.g.][]{Kilic2026b}. The models predict that the core begins to crystallize at $T_{\rm eff}\approx18{,}300$\,K, and $\approx23\%$ of its mass has crystallized at the temperature of Gaia BH27.

We briefly compare the WD in Gaia BH27 to the WD in Gaia BH21 \citep{Mazeh2026}, the next-nearest BH. Fitting its broadband spectral energy distribution with hydrogen-atmosphere models, we infer $T_{\rm eff}=8609\pm125$\,K and $R=0.0194\pm0.0006\,R_\odot$. A WD this large has a low mass and most likely a helium core. The He-core cooling models of \citet{Althaus2013}, which have the thick hydrogen envelopes expected from binary evolution, give $M=0.35\pm0.02\,M_\odot$, consistent with the $0.37\pm0.03\,M_\odot$ adopted by \citet{Mazeh2026}, and a cooling age of $\approx1.1$\,Gyr.

In contrast to the massive WD in BH27, the WD in BH21 is a low-mass object that is a product of envelope stripping by a companion -- presumably, the BH. Its mass is roughly what is expected for an object formed by stable mass transfer \citep{Rappaport1995} at a $\sim 200$\,d orbital period. Thus BH27 and BH21 appear to have rather different formation histories.

\section{Nature of the companion}
\label{sec:companion}

Three independent datasets detect the orbital motion of the WD: {\it Gaia} epoch astrometry, ground-based astrometry from five surveys, and light-travel delay of its rotational modulation (Section~\ref{sec:ZTF}). All three datasets imply that the companion has a mass of $M_2 \sim 9\,M_\odot$. Here we briefly consider different possibilities for the nature of the companion.

\paragraph{A normal star?}
A $9\,M_\odot$ main-sequence companion would have a luminosity of $L \approx 5,000 L_\odot$ and $M_V\approx-2$. At 129\,pc, it would be a naked eye star, with $G\approx3.5$. An evolved star of this mass would be brighter still. Joint fitting of the astrometric orbit, which traces the photocenter, and the rotation timing orbit, which traces the WD, allows us to directly constrain the flux ratio. This yields a $2\sigma$ upper limit of $\beta<0.027$, where $\beta$ is the fraction of the $G-$band light from the companion. The companion's G-band absolute magnitude is thus $M_G \gtrsim 16.3$, about 20 million times fainter than a $9\,M_\odot$ main-sequence star.

\paragraph{Several normal stars?}
Our inferred limit of $M_G \gtrsim 16.3$ means that the companion is fainter than a $\approx 0.08\,M_\odot$ star at the hydrogen burning limit. Since explaining the companion's mass would require $>100$ such objects, we can reject any scenario involving a stellar inner binary or multiple system.

\paragraph{Multiple compact objects?}
The companion is too massive to be a single neutron star (NS) or a NS binary, so there is no viable scenario that does not involve a BH. A BH+BH or BH+NS inner binary cannot be ruled out based on the data. A BH+WD inner binary is possible only if the WD is unusually faint ($M_G \gtrsim 16.3$).

We conclude that a single BH is the simplest explanation.

\begin{figure*}[t]
\centering
\includegraphics[width=0.9\textwidth]{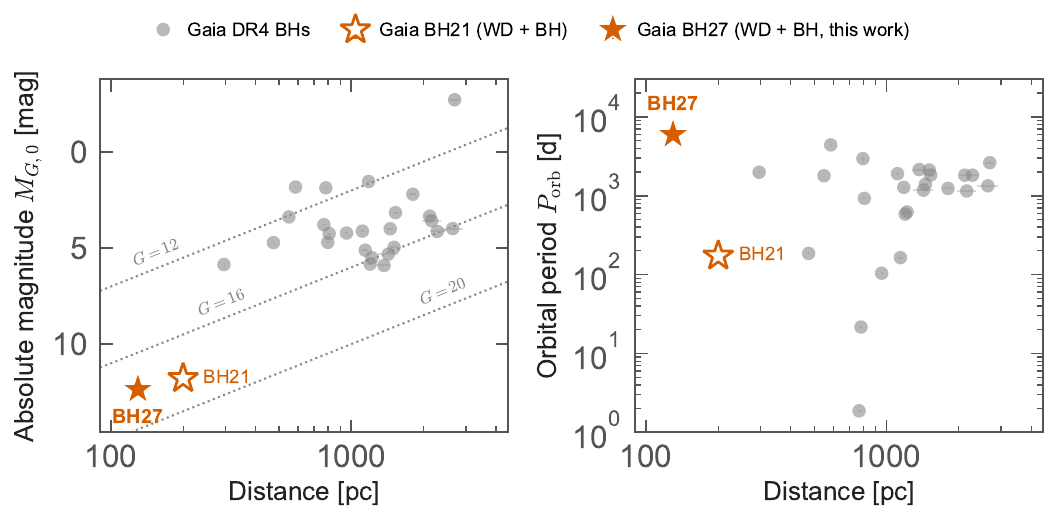}
\caption{Gaia BH27 (filled star) compared to the 26 BH binaries with robust orbits from {\it Gaia} DR4 \citep{Mazeh2026}. An open star marks Gaia BH21, the other known WD + BH binary. Left: extinction-corrected absolute magnitude versus distance. Dotted lines show constant apparent magnitudes $G=12$, 16, and 20 in the absence of extinction. Right: orbital period versus distance. Distances and absolute magnitudes use parallaxes corrected for the zero point \citep{Lindegren2026}. Extinctions for the comparison sample are from the 3D dust maps of \citet{Green2019} and \citet{Edenhofer2024}, except for Gaia BH15, for which we adopt $A_V=4.2$ from \citet{Mazeh2026}.}
\label{fig:bh_comparison}
\end{figure*}

\section{Discussion}
\label{sec:disc}

Gaia BH27 is now both the nearest and the intrinsically faintest star known to orbit a BH (Figure~\ref{fig:bh_comparison}). With a $G$-band absolute magnitude $M_{G,0}\approx 12.3$, it is more than six magnitudes fainter than the faintest main-sequence star known to orbit a BH. The next-nearest and next-faintest known BH companion is Gaia BH21, at a distance of $\approx 200$ pc and absolute magnitude $M_{G,0}\approx 11.8$.\footnote{Since the first posting of this paper, two additional BH + WD binaries have been discovered, Gaia BH44 and BH46 (El-Badry et al., submitted).} This implies that WD companions to BHs in AU-scale orbits are far more common than low-mass ($\lesssim 1\,M_\odot$) main-sequence stars. This is consistent with predictions of evolutionary models \citep[e.g.][]{Wiktorowicz2019, Olejak2020, Kiato2026} and reflects the fact that most BHs have relatively massive companions that have already terminated their evolution.

Gaia BH27 also has the longest orbital period of the known BH binaries: 16.3\,yr, compared to 12.0\,yr for Gaia BH3, the next longest \citep{GaiaCollaboration2024, Mazeh2026}. Its photocenter orbit, with $a_0=95$\,mas, is also more than three times larger than that of any other BH binary (28\,mas for Gaia BH3). This is what allows ground-based astrometry to constrain an orbit that is longer than the {\it Gaia} DR4 baseline.

\subsection{Formation history}
\label{sec:formation}

As with most of the recently discovered dormant BH binaries, the formation history of Gaia BH27 is uncertain. Indeed, as we discuss below, the system presents new puzzles not relevant to other Gaia BHs.

Were it not for the WD's unusual spectral type and rapid rotation, one could straightforwardly interpret the system as a product of stable mass transfer. Depending on its mass transfer history, a $1.1\,M_\odot$ WD likely descends from a $5-8\,M_\odot$ progenitor. The system's current separation is roughly compatible with hosting a red supergiant or super-AGB star that fills its Roche lobe. And the system's eccentricity, $e\approx 0.13$, is rather low for a system of such a long period. These considerations would then suggest a scenario in which the system evolved from an AU-scale binary containing an intermediate-mass star and a BH, with the orbit widening and undergoing partial tidal circularization through stable mass transfer.

However, the unusual properties of the WD cast doubt on this scenario. The WD's rapid rotation, magnetism, and carbon-rich atmosphere are all properties that one would most plausibly interpret as evidence that the object is the product of a WD merger. Gaia BH27's luminous component belongs to a small population of massive WDs with carbon-rich atmospheres: hot DQs, with nearly pure carbon atmospheres and $T_{\rm eff}\approx18{,}000$--$24{,}000$\,K \citep{Dufour2007, Dufour2008a}; warm DQs, which extend this sequence down to $\approx10{,}000$\,K; and the DAQs, whose atmospheres are hydrogen-dominated \citep{Hollands2020} and which form a continuous sequence in hydrogen abundance with the warm DQs \citep{Kilic2024}. These stars are likely unrelated, from an evolutionary standpoint, to classical cool DQs, whose atmospheric carbon is attributed to convective dredge-up \citep{Koester2019, Coutu2019}. Instead, several properties suggest that hot and warm DQs and DAQs formed via WD mergers: their masses cluster near $1.1\,M_\odot$ \citep{Kilic2025}, their kinematics are those of an old population despite young cooling ages \citep{Dunlap2015, Kawka2023, Kilic2024}, and their envelopes contain less hydrogen and helium than single-star evolution predicts \citep{Hollands2020}. With $T_{\rm eff}=16{,}260$\,K, $M_1=1.10\,M_\odot$, and $\log({\rm C/H})=1.79$, Gaia BH27 is a typical warm DQ.

Magnetism and rapid rotation, which mergers are also expected to produce \citep[e.g.][]{GarciaBerro2012, Caiazzo2021}, are common in this population, at least at its hot end. At least 70\% of hot DQs are magnetic \citep{Dufour2008b, Dufour2013}, a much higher incidence than among WDs in general \citep{Ferrario2015}, and several vary photometrically, with periods from minutes to days \citep{Montgomery2008, Lawrie2013, Williams2016}. This variability, first interpreted as pulsation, is now generally attributed to the rotation of a magnetic, inhomogeneous surface \citep{Lawrie2013, Williams2016}. Fields are less commonly detected at lower temperatures. In DESI DR1, 7 of the 70 DQs are magnetic, and magnetic DQs are relatively common above $\approx15{,}000$\,K but not below \citep{Kilic2026}. Within 100\,pc, 3 of the 20 massive DQs are magnetic \citep{Jewett2024}. %
At $T_{\rm eff}=16{,}260$\,K, Gaia BH27 lies in the temperature range where magnetic DQs are common. Its 21.7\,min rotation period (Section~\ref{sec:ZTF}) is comparable to those of hot DQs, as is its median field of $\approx2$\,MG (Section~\ref{sec:specresults}).

Assuming the WD is a merger product, the system most likely formed as a hierarchical triple. The low eccentricity of the outer orbit in particular would seem to disfavor scenarios in which the BH was dynamically paired with the WD or its progenitor binary. The parameter space of possible initial triples that could have led to the system as we see it is sufficiently broad that we defer evolutionary models to future work.

\subsection{Prospects for future characterization}
\label{sec:future}
Our best-fit orbit predicts an RV semi-amplitude of $K_{\rm WD} = 18.0\pm 0.2\,{\rm km\,s^{-1}}$. Measuring precise RVs for the WD is likely possible but will be challenging due to its inhomogeneous surface and rapid rotation. Since the rotation-timing orbit already measures the integral of the RV curve, RVs seem unlikely to significantly tighten constraints on the orbit. However, they would measure the systemic velocity of the binary, which is currently poorly constrained ($\gamma=-24\pm35\,{\rm km\,s^{-1}}$; Section~\ref{sec:specresults}). Together with the proper motion and parallax, this would give the system's 3D space velocity, which would constrain the natal kick of the BH and test whether the system has the kinematics of an old population. Astrometry from {\it Gaia} DR5 will tighten the {\it Gaia}-only constraints significantly, probably exceeding the precision of the current joint fit. On a shorter timescale, high-cadence spectroscopy of the WD could reveal changes in its surface composition or magnetic field with rotational phase \citep[e.g.][]{Caiazzo2023}. Ultraviolet spectroscopy could measure the atmospheric parameters and abundances of the WD with higher precision than our fit to the optical data.

\subsection{Prospects for future discoveries}
\label{sec:prospects}

\begin{figure*}[t]
\centering
\includegraphics[width=\textwidth]{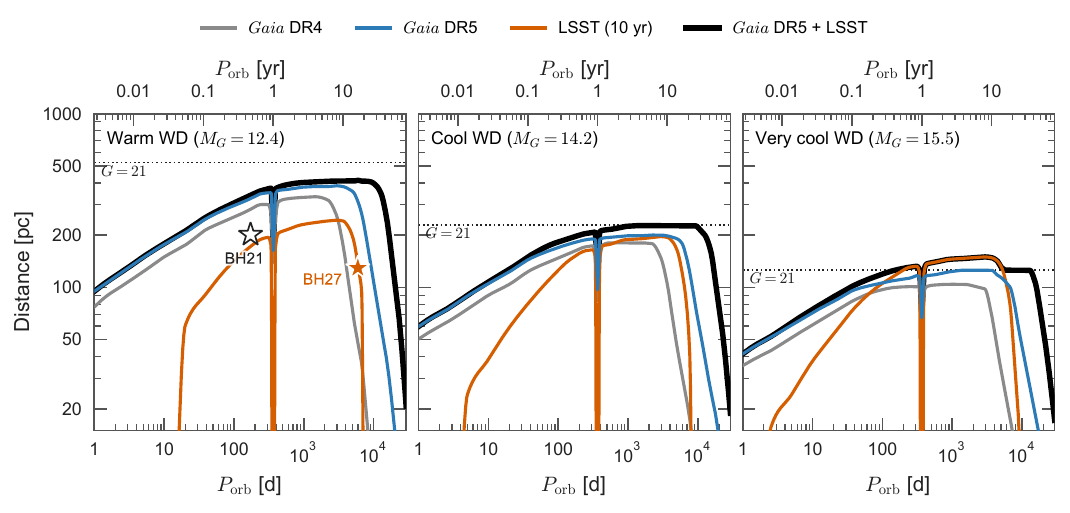}
\caption{Distance within which half of all simulated WD+BH binaries can be detected astrometrically as a function of orbital period. Panels show WDs with different absolute magnitudes. Dotted lines in each panel mark the distance beyond which the WD is fainter than $G=21$ and will not be detected by {\it Gaia}. {\it Gaia} dominates the sensitivity at short periods. Combining {\it Gaia} DR5 with LSST approximately doubles the longest accessible period, from $\approx 20$ to $\approx 40$\,yr. For the coolest WDs, LSST is sensitive to BH companions beyond the {\it Gaia} detection limit, and the LSST may detect nearby old WD+BH binaries without {\it Gaia} counterparts.  }
\label{fig:lsst}
\end{figure*}

Gaia BH27 could in principle have been detected without {\it Gaia} data: the combination of ground-based astrometry and rotation timing constrain the orbital period, distance, and companion mass tightly (Figure~\ref{fig:corner}). However, the very precise {\it Gaia} astrometry made it much easier to recognize the system as interesting: a blind search  beginning with ground-based astrometry likely would have encountered significantly more false positives. Nevertheless, such searches could potentially detect more nearby BHs in very long-period orbits.

Here, we briefly consider prospects for detecting long-period WD+BH binaries with the Rubin Observatory's Legacy Survey of Space and Time \citep[LSST;][]{Ivezic2019}, which will soon provide hundreds of epochs of astrometry for most nearby WDs in the southern sky. Joint modeling of {\it Gaia} and LSST data will improve on the sensitivity of {\it Gaia} both by extending the observing baseline to $\sim$22\,yr and by detecting WDs that are too faint for {\it Gaia} to detect at all.

Using \texttt{gaiamock} \citep{El-Badry2024}, we simulate observations of WD+BH binaries observed by {\it Gaia} DR4, {\it Gaia} DR5, and LSST. We consider binaries with $M_1=0.6\,M_\odot$ and $M_2=9\,M_\odot$. We draw eccentricities from a uniform distribution between 0 and 0.6, and we assume random orientations, orbital phases, and positions within the LSST footprint. We predict the apparent magnitudes of the WDs using the cooling models of \citet{Camisassa2016}. We adopt epoch-level uncertainties measured from DR4 as a function of magnitude \citep{El-Badry2026openorbit}. We assume, conservatively, that DR5 will have the same epoch-level uncertainties. For LSST, we assume 770 visits in the $grizy$ bands over 10\,yr, beginning in mid-2026, distributed over realistic observing seasons. We assign each visit an uncertainty of 10\,mas per coordinate, which we add in quadrature to the photon noise expected for a source of the WD's magnitude \citep{Ivezic2019}. In Rubin's Data Preview 2 \citep{RubinObservatory2026}, we find that the positions of bright stars scatter by only 2--4\,mas from visit to visit, so our predictions for LSST are also conservative.

We consider a BH to be detected if the data rule out all orbits with $M_2\leq 3\,M_\odot$ at $\Delta\chi^2>9$ when the parallax, proper motion, and all other orbital parameters are left free. We also require that a single-star solution is ruled out with $\Delta\chi^2>50$.  Figure~\ref{fig:lsst} shows the distance within which 50\% of the simulated WD+BH binaries are detected, as a function of orbital period and for WDs of three different absolute magnitudes. The sensitivity initially increases with period, because wider binaries have larger angular orbits. At $P_{\rm orb}\lesssim 100$\,d, it is set almost entirely by {\it Gaia}: the orbits are too small for LSST to improve the constraints significantly. The sensitivity then falls off steeply once the period exceeds about twice the observing baseline. As a result, DR4 alone is sensitive to BHs with periods up to $\approx 10$\,yr, and DR5 alone will be sensitive to periods up to $\approx 22$\,yr. Combining DR5 with LSST extends this limit to more than 40 yr. Assuming the luminosity function and space density of WDs within 40\,pc \citep{GentileFusillo2021, OBrien2024} and a scale height of 300\,pc, we estimate that the number of WDs across the sky for which a BH companion with a period of 20--50\,yr could be detected will increase from $\approx 45{,}000$ with DR5 alone to $\approx 165{,}000$ with DR5 and LSST.

To predict how many WD+BH binaries these data will reveal, we adopt the space density inferred by El-Badry et al. (submitted), who model the population of WD+BH binaries detectable with DR4 and archival astrometry. In their model, about one in 40,000 WDs has a BH companion with a period between 100\,d and 20\,yr, and the period distribution is log-uniform. Extrapolating this distribution to 50\,yr, we expect $\approx 8$ detections with DR5 alone and $\approx 10$ with DR5 and LSST. The expected number with periods longer than 10\,yr increases from $\approx 1.4$ to $\approx 2.5$. These predictions are, however, uncertain, because the period distribution at long periods is presently unconstrained.

LSST will also characterize many WDs that are too faint for {\it Gaia} to detect at all. For the coolest WDs ($M_G\gtrsim 15$), LSST alone will be sensitive to BH companions beyond the distance at which {\it Gaia} can detect the WD (right panel of Figure~\ref{fig:lsst}). Because measuring reliable parallaxes with LSST data alone is likely to be challenging, this increases the search volume only modestly. Nevertheless, WD+BH binaries discoverable with LSST alone may include some of the nearest BHs. For example, an analog of Gaia BH27 with a cooling age of 7\,Gyr at a distance of 100\,pc would have $G\approx 21.2$, below the {\it Gaia} detection limit. LSST data would detect its orbital motion at high significance, and for more than half of orbital orientations, it would constrain the companion to be a BH. It is thus possible that the nearest known BH will ultimately be detected by LSST.

Beyond LSST, wide-field surveys with {\it Euclid} and {\it Roman} will provide sub-milliarcsecond-precision astrometry across about half of the sky in the next few years \citep{EuclidCollaboration2025, Sanderson2019}, and perhaps eventually, the whole sky \citep[e.g.][]{Bedin2025, Han2026}. We are optimistic that joint modeling of epoch astrometry from {\it Gaia}, precise space-based astrometry from these missions, and many-epoch moderate-precision astrometry from ground-based facilities will constrain many binary orbits inaccessible with {\it Gaia} alone.

\section{Conclusions}
\label{sec:conclusions}

Using a combination of {\it Gaia} DR4 astrometry, ground-based astrometry from several surveys, and light curves from ZTF, we have discovered Gaia BH27, a binary containing the closest currently known BH. Basic properties of the system are summarized in Table~\ref{tab:system}. The WD is massive, rapidly rotating, and has a carbon-dominated atmosphere, suggesting it is a merger product. Timing the arrival-time variations of the WD's rotational modulation due to its changing light-travel time allows us to beautifully validate the astrometric orbit. The same concept is frequently used in the study of radio pulsars, but to our knowledge, this is the first time optical modulation of a rotating WD, or any other object, has been used to characterize the orbit of a non-accreting binary.\footnote{The qualifier ``non-accreting'' is required because orbital modulation is detectable in the arrival times of the rapidly-rotating accretor in the cataclysmic variable AE Aquarii \citep{Patterson1979}.}

Gaia BH27 is unusual, even in the context of other known Gaia BHs. It has the longest orbital period, the intrinsically faintest luminous companion, and that companion likely formed through a merger.  At 129 pc, the WD is bright enough for precise Gaia astrometry and its 95 mas orbit is large enough to be recognized and constrained with archival ground-based imaging.  Placed even at 300 pc -- the distance of the nearest known BH not orbited by a WD -- it would likely have been too faint for its orbit to be recognized and characterized with currently available surveys. The system is in some ways reminiscent of Sirius B, the nearest known WD: that object is also an unusual, massive WD detectable only due to its extreme proximity. The fact that the two nearest known BHs have WD companions suggests that BH+WD binaries, including systems with complex evolutionary histories like Gaia BH27, may be relatively common. More are likely to be discovered in the next several years.

\section*{acknowledgments}

We are grateful to Mukremin Kilic, Cheyanne Shariat, and Sunny Wong for helpful discussions. We thank the organizers and participants of the Pasadena Gaia DR4 hackathon, hosted at the Carnegie Observatories, for exciting discussions and collaboration. We thank the {\it Gaia} Data Processing and Analysis Consortium for working to produce the {\it Gaia} data over the last two decades, and members of the {\it Gaia} black hole task force for collaboration in early analysis of this data. This research was supported by NSF Grant AST-2540180, a Research Fellowship from the Alfred P. Sloan Foundation, and a Packard Fellowship for Science and Engineering from the David and Lucile Packard Foundation.

We used AI models, primarily Anthropic's Claude Opus 5.5, extensively in this project for data analysis and figure preparation. Although Claude dramatically accelerated the analysis, it was mainly the human authors who frolicked, danced, and sparked.

This work has made use of data from the European Space Agency (ESA) mission {\it Gaia} (\url{https://www.cosmos.esa.int/gaia}), processed by the {\it Gaia} Data Processing and Analysis Consortium (DPAC, \url{https://www.cosmos.esa.int/web/gaia/dpac/consortium}). Funding for the DPAC has been provided by national institutions, in particular the institutions participating in the {\it Gaia} Multilateral Agreement.

Based on observations obtained with the Samuel Oschin 48-inch Telescope at the Palomar Observatory as part of the Zwicky Transient Facility project. ZTF is supported by the National Science Foundation under Grant No. AST-1440341 and a collaboration including Caltech, IPAC, the Weizmann Institute for Science, the Oskar Klein Center at Stockholm University, the University of Maryland, the University of Washington, Deutsches Elektronen-Synchrotron and Humboldt University, Los Alamos National Laboratories, the TANGO Consortium of Taiwan, the University of Wisconsin at Milwaukee, and Lawrence Berkeley National Laboratories. Operations are conducted by COO, IPAC, and UW.

\newpage

\newpage

\bibliography{manuscript}
\bibliographystyle{mnras}

\appendix

\section{Ground-based astrometry}
\label{sec:appendix}

\begin{figure*}
\centering
\includegraphics[width=\textwidth]{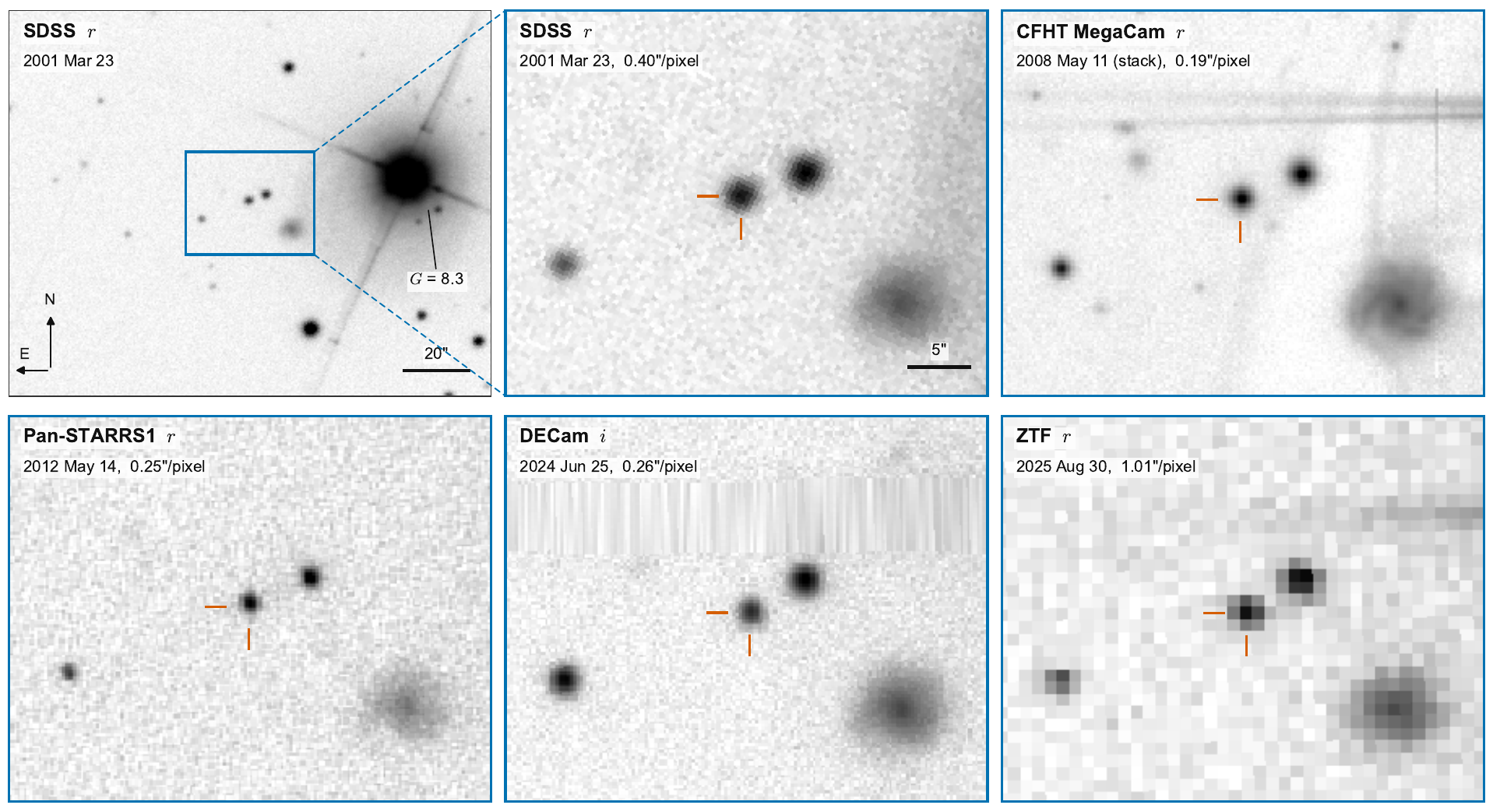}
\caption{Example images of Gaia BH27 from each survey we analyze. Top left panel shows a $150\arcsec\times120\arcsec$ SDSS $r$-band image; box marks the $40\arcsec\times32\arcsec$ region shown in the other panels. Orange ticks mark the WD, which moves 1\farcs2 to the southwest between the SDSS and ZTF images. We resample the images without interpolation, so the native pixels of each survey are visible. The $G=8.3$ star 49\arcsec\ to the west produces the halo and diffraction spikes in the SDSS image and the interpolated bleed trail north of the WD in the DECam image.}
\label{fig:finder}
\end{figure*}

This appendix describes how we measured the position of the WD in archival ground-based images taken between 2000 and 2026. Figure~\ref{fig:finder} shows the field as it appears in each dataset. Section~\ref{sec:app_centroids} describes how we measure centroids on the images, and the sections that follow describe calibration of astrometry from each survey.

\subsection{Centroid measurements}
\label{sec:app_centroids}

For SDSS, CFHT, Pan-STARRS1, and DECam, we measure the positions of the WD and the reference and control stars on the images. We predict the pixel position of each star from the image header and fit an elliptical Gaussian plus a planar background to a cutout around it via unweighted least squares. The planar background absorbs the local gradient from the halo of the bright star. We first fit the widths and orientation of the Gaussian for bright, unsaturated stars, and then hold their median values fixed for all stars in the image, so that the free parameters for each star are its centroid, amplitude, and three background terms. We simultaneously fit any other {\it Gaia} source that falls in the cutout. We convert the centroids to sky coordinates with the image header and pass them through the frame solution described in Section~\ref{sec:app_frame}.

A Gaussian is not an accurate model of the instrument PSFs, but this does not limit our astrometry, because the measurement is differential: we fit the same model to the WD and to the reference stars, so the frame solution absorbs centroid biases common to all stars. We tested fitting an empirical PSF instead. We found that this does not reduce the scatter of the control stars and changes the position of the WD by much less than the uncertainties.

\subsection{SDSS}
\label{sec:app_sdss}

The SDSS Legacy Survey \citep{York2000, Abazajian2009} imaged Gaia BH27's field three times with the SDSS camera \citep{Gunn1998} on the 2.5\,m telescope at Apache Point Observatory \citep{Gunn2006}, in drift-scan runs 1345 (2000 April 5), 2206 (2001 March 23), and 4679 (2004 June 14), each with an effective exposure time of 54\,s per band. These are the earliest images of the WD we analyze, taken 10 to 14 years before {\it Gaia} began observing.

The SDSS catalog positions \citep{Pier2003} are biased by the halo of the $G=8.3$ star: in run 4679, the catalog centroids of both the WD and its 5\farcs4 neighbor differ by about 110 mas from those that we measure on the image. We therefore measure positions on the calibrated frames of Data Release 17 \citep{Abdurrouf2022}, using 42 to 51 reference stars within 4\arcmin\ of the WD. The frame residuals are 10 to 14 mas per coordinate. We use the $r$ and $i$ frames, yielding six measurements. We do not use the $g$ frames, in which the positions are least precise (control stars scatter by 15 mas, compared to 9 mas in $r$ and 7 mas in $i$) and the refraction correction is four times larger than in $r$. The $r$ and $i$ frames of a run share their reference stars, but the residuals of the control stars in the two are only weakly correlated (correlation coefficient 0.24), so we treat them as independent. We multiply the SDSS uncertainties by 0.73 based on the scatter of the control stars. Most of the difference arises because the assigned uncertainties come from a single transformation for the whole field, which is less accurate than the local transformations that we use to measure positions; in addition, the reference stars that set the uncertainties are on average 0.2 mag fainter than the WD.

\subsection{CFHT MegaCam}
\label{sec:app_cfht}

The Canadian Astronomy Data Centre archive contains three 240\,s $r$-band exposures of the field taken with MegaCam \citep{Boulade2003} on 2008 May 11, one hour apart, at airmass 1.01 to 1.05. They were taken as part of the high-ecliptic-latitude extension of the Canada-France Ecliptic Plane Survey \citep[CFEPS;][]{Petit2017}, a search for trans-Neptunian objects (CFHT program 08AF25, PI J.-M. Petit).

We measure centroids on the images processed by the Elixir pipeline \citep{Magnier2004}. With 0\farcs185 pixels, the stars are well sampled. The image headers do not describe the distortion of the MegaCam focal plane, so we add quadratic terms to the frame solution, which uses 26 to 29 reference stars within 230\arcsec. The frame residuals are then 2.6 to 3.3 mas per coordinate (compared to 76 to 102 mas for a linear solution), and the control stars scatter by 2.1 mas. The three positions of the WD agree to within 8 mas in right ascension and 1 mas in declination. Because the three exposures use the same reference stars, they share the errors of the frame solution, such as the proper-motion errors of the reference stars propagated over nine years: the control stars scatter between the exposures by only 0.6 times their uncertainties, but about their {\it Gaia} positions by 1.07 times. We therefore average the three exposures into a single position and assign it the median uncertainty of the three, 2.9 mas per coordinate, without reducing it by $\sqrt{3}$. This is the most precise ground-based measurement in the fit. MegaCam also observed the field in the $u$ band in 2015, 2022, and 2024 \citep{Ibata2017}, but those exposures contain too few reference stars for a reliable frame solution.

\subsection{Pan-STARRS1}
\label{sec:app_ps1}

Pan-STARRS1 observed the field between 2010 March and 2014 October for its $3\pi$ Steradian Survey \citep{Chambers2016}, with exposure times of 30 to 80\,s. We measure positions on the single-epoch ``warp'' images, which the pipeline resamples onto a fixed grid of 0\farcs25 pixels \citep{Waters2020}, retrieved as cutouts from the MAST image server. The WD lies on the boundary between two sky cells, which share the same pixel grid, so we merge the cutouts of each exposure from both cells. Of the 136 exposures that cover the WD, it falls on unmasked pixels in 48. We solve each of these against a median of 43 reference stars within 3\farcm6. We exclude seven exposures: four with uncertainties above 60 mas (one in $z$ and three in $y$), and three that deviate from the orbit defined by the other data by more than $4\sigma$ (one in $i$ and two in $g$, from two nights in 2013 June that also give outlying positions for the control stars). This leaves 41 exposures: 5 in $g$, 12 in $r$, 12 in $i$, 7 in $z$, and 5 in $y$.

As for SDSS, the halo of the bright star biases the catalog positions. In the Pan-STARRS1 Data Release 2 detection table \citep{Magnier2020, Flewelling2020}, the positions of the WD are offset from the orbit defined by the other data by $(-9.0\pm3.5,\,-2.9\pm3.5)$ mas in $(\Delta\alpha^{*},\Delta\delta)$, and those of the 5\farcs4 neighbor are offset from its {\it Gaia} position by $-7.9\pm2.8$ mas in right ascension. Both offsets disappear in our image-based positions. In the joint fit, the image-based positions of the WD deviate from the model by $(1.4\pm2.4,\,-3.7\pm2.4)$ mas, consistent with zero.

\subsection{DECam}
\label{sec:app_decam}

The NOIRLab Astro Data Archive contains 19 exposures of the field taken with DECam \citep{Flaugher2015} on the 4\,m Blanco telescope by two public surveys. The DECam Legacy Survey (DECaLS; NOIRLab proposals 2014B-0404, PIs D. Schlegel and A. Dey, and 2016A-0190, PI A. Dey), part of the DESI Legacy Imaging Surveys \citep{Dey2019}, took 14 $g$, $r$, and $z$ exposures of 41 to 250\,s between 2016 July and 2018 August. The DECam Local Volume Exploration Survey (DELVE; proposal 2019A-0305, PI A. Drlica-Wagner; \citealt{Drlica-Wagner2021}) took five 90\,s $i$-band exposures between 2024 April and 2025 June, more than four years after the end of the {\it Gaia} DR4 observations.

We measure centroids on the detector containing the WD in the images processed by the DECam Community Pipeline \citep{Valdes2014}, skipping exposures in which the WD is within 60 pixels of the edge of the detector. The image headers include the pipeline's distortion solution, so a linear frame solution suffices. It uses reference stars within 230\arcsec, or within 150\arcsec\ when the WD is near the edge of the detector. Of the 13 resulting solutions, we reject two $g$-band exposures with frame residuals of 47 and 97 mas. The remaining 11 exposures (3 each in $g$, $r$, and $i$, and 2 in $z$; 8 from DECaLS and 3 from DELVE) have frame residuals of 6 to 32 mas. For each, we adopt as the uncertainty the larger of the frame residual and the scatter of reference stars of similar brightness, which gives a median of 13 mas per coordinate. The bleed trail of the $G=8.3$ star passes 5 to 11\arcsec\ north of the WD (Figure~\ref{fig:finder}), outside the region used for centroiding.

From Cerro Tololo, the field never rises above an airmass of 1.7, so refraction is large and always displaces the WD in nearly the same direction (south). It also displaces the control stars, whose colors span $0.8<G_{\rm BP}-G_{\rm RP}<2.6$, by different amounts. Before comparing their scatter to the assigned uncertainties (Section~\ref{sec:app_frame}), we correct each control star for refraction using Equation~\ref{eq:dcr}, with the coefficients $\kappa_b$ from the orbit fit scaled linearly with the star's $G_{\rm BP}-G_{\rm RP}$ color relative to the reference stars. This correction reduces the scatter of the control stars from 1.17 to $0.75^{+0.44}_{-0.10}$ times the assigned uncertainties, where we estimate the uncertainty by bootstrapping over control stars. The uncertainty is large because the control stars scatter by 0.7 times the assigned uncertainties in the seven exposures with more than 30 reference stars, but by 1.6 times in the four in which the WD is near the edge of the detector. Because the ratio is consistent with 1, we do not rescale the DECam uncertainties, unlike those of SDSS.

\subsection{ZTF}
\label{sec:app_ztf}

ZTF \citep{Bellm2019, Graham2019, Dekany2020} has observed the field several hundred times per year since 2018 March. We use the PSF-fit source catalogs that the ZTF pipeline produces for each exposure \citep{Masci2019}, retrieved from the NASA/IPAC Infrared Science Archive. The archive contains 4,035 exposures of the WD taken through 2026 February, 97\% of them in ZTF field 635. Of the 4,035 exposures, 3,515 have no quality flags set and seeing better than 4\arcsec\ (1,561 in $g$, 1,754 in $r$, and 200 in $i$, nearly all of 30\,s). From each catalog, we keep sources within 5\farcm2 of the WD with signal-to-noise ratio above 8 and shape parameters consistent with a point source ($|{\tt sharp}|<0.6$, ${\tt chi}<5$). We obtain a frame solution for 3,483 exposures, with a median of 89 reference stars, and remove four exposures in which the WD deviates by more than $4\sigma$ from the median of its band and season.

A single ZTF exposure constrains the position of the WD only to 30 to 45 mas per coordinate, but the formal uncertainty of a seasonal mean is 1.4 mas. At that level systematic errors dominate. We characterize three of these systematics below using the reference and control stars.

\paragraph{Magnitude-dependent offsets.} Relative to the {\it Gaia} frame, the right ascensions of typical stars shift by about 40 mas per magnitude in $g$ and 25 mas per magnitude in $r$ in exposures taken from 2020 onward, and by 5 to 12 mas per magnitude in 2018 and 2019. There is no trend in declination. Centroids that we measure on the ZTF science images, in the same way as for the other surveys (Appendix~\ref{sec:app_centroids}), show the same trend, so it is present in the pixel data and presumably arises in the detector, for example from charge transfer inefficiency along the readout direction. Left uncorrected, this biases the position of the WD by an amount that depends on its brightness relative to the reference stars, and it makes the $g$ and $r$ positions disagree. We therefore add to the frame solution of each exposure a quadratic polynomial in $m-m_{\rm WD}$, where $m$ is the instrumental magnitude of a star and $m_{\rm WD}$ that of the WD, so that the zeropoint of the transformation applies to stars of the WD's brightness. We find no significant dependence on magnitude in the SDSS, CFHT, Pan-STARRS1, or DECam data.

\paragraph{Color-dependent offsets.} Positions also depend on color, in a way that does not change with zenith distance and so presumably arises in the telescope and camera rather than in the atmosphere. Because ZTF nearly always observes the field  at the same place in its focal plane (CCD~6, quadrant~3 of field 635), the effect has a fixed direction. We measure it from the frame residuals of the reference stars, whose colors span $0.3<G_{\rm BP}-G_{\rm RP}<3$, by fitting them separately for each field, band, and season with a term linear in color and a term proportional to color times $\tan z$, which describes refraction. For field 635, the first term is 2 to 8 mas per magnitude of $G_{\rm BP}-G_{\rm RP}$ in each coordinate, largest in $g$, and varies by a few mas per magnitude between seasons. The frame zeropoint refers to the mean color of the reference stars, so this term displaces the WD, which is 1.5 mag bluer than typical reference stars. We correct each ZTF position of the WD by extrapolating the linear color term to its color; the correction has a median of $(8.1,6.3)$ mas in $g$, $(6.8,3.8)$ mas in $r$, and $(3.9,1.4)$ mas in $i$.

\paragraph{Seasonal floor.} For each control star with at least 300 exposures, we apply the color correction, fit and remove a constant offset from its {\it Gaia} position and a refraction term in each band, as we do for the WD in the orbit fit, and average the residuals by season. The WD, 49\arcsec\ from the bright star, has the same single-exposure scatter as control stars of similar brightness. We find that the seasonal means of control stars scatter by 3.0 mas in right ascension, compared to 2.2 mas expected from the random errors, which implies a systematic error of 2.1 mas per season; in declination, the scatter is consistent with the random errors. The seasonal means of the WD in $g$ and $r$, relative to the orbit defined by the other data, show a similar excess over their random errors, 1.6 mas in right ascension and 2.3 mas in declination. We therefore multiply the ZTF uncertainties by 1.8, so that the uncertainty of a seasonal mean of the WD is the quadrature sum of its formal value (1.4 mas) and a 2.1 mas floor. This does not mean that the single-exposure uncertainties are underestimated: for control stars within 0.75 mag of the WD, the single-exposure scatter is 1.04 times the uncertainty of the WD in the same exposure.

The floor is not an artifact of the catalog PSF fitting. Positions that we measure on the images and calibrate in the same way have the same single-exposure scatter (to within 5\%) and the same or a larger seasonal floor, and their seasonal means correlate with those from the catalogs (correlation coefficient 0.7, excluding two control stars that the image fits measure poorly). We therefore use the catalog positions. Because of the floor, the full set of ZTF exposures constrains the orbit little better than a subset of a few hundred would; its value lies in the dense and uniform coverage of the eight years since 2018.

\end{document}